\documentclass[11pt]{article}

\usepackage[margin=0.8in]{geometry}
\usepackage[T1]{fontenc}
\usepackage{lmodern}
\usepackage{amsmath,amsfonts,amssymb,amsthm,mathtools}
\usepackage{graphicx,xcolor,booktabs,needspace}
\usepackage{microtype}
\usepackage{cite}
\definecolor{linkblue}{RGB}{19,65,125}
\usepackage[colorlinks,allcolors=linkblue,bookmarksnumbered]{hyperref}
\hypersetup{pdftitle={Quantum Algorithm for Projected Linear systems and Linear ODEs with Additive Complexity},pdfauthor={}}

\allowdisplaybreaks
\renewcommand{\baselinestretch}{1.2}
\newtheorem{theorem}{Theorem}
\newtheorem{lemma}{Lemma}
\theoremstyle{definition}
\newtheorem*{remark}{Remark}
\newtheorem{result}{Result}
\AddToHook{env/result/before}{\Needspace{5\baselineskip}}
\AddToHook{env/lemma/before}{\Needspace{4\baselineskip}}
\newenvironment{lemproof}[1]{%
  \Needspace{4\baselineskip}%
  \begin{proof}[\hypertarget{proof-#1}{Proof of Lemma~\ref{#1}}]%
}{\end{proof}}
\newcommand{\parthead}[1]{\par\smallskip\noindent\textbf{#1.}\enspace\ignorespaces}

\newcommand{\norm}[1]{\left\lVert#1\right\rVert}
\newcommand{\col}[2]{\begin{pmatrix}#1\\#2\end{pmatrix}}
\newcommand{\BE}{\mathrm{BE}}
\newcommand{\sv}{\mathrm{SV}}
\newcommand{\odd}[1]{\left\lceil #1\right\rceil_{\mathrm{odd}}}
\newcommand{\eps}{\varepsilon}
\newcommand{\ii}{\mathrm i}
\newcommand{\dd}{\mathrm d}
\DeclareMathOperator{\diag}{diag}
\DeclareMathOperator{\ran}{ran}
\DeclareMathOperator{\acosh}{arcosh}
\DeclareMathOperator{\atanh}{artanh}

\let\le\leqslant
\let\leq\leqslant
\let\ge\geqslant
\let\geq\geqslant

\title{\vspace{-5mm}Quantum Algorithms for Projected Linear Systems and Linear ODEs with Additive Complexity}
\author{Yixuan Liang$^{1,2}$, Jin-Peng Liu$^{1,3,4,5,\thanks{Corresponding author: liujinpeng@tsinghua.edu.cn}}$ \\ 
\footnotesize $^{1}$ Yau Mathematical Sciences Center, Tsinghua University\\
\footnotesize $^{2}$ Qiuzhen College, Tsinghua University\\
\footnotesize $^{3}$ Institute for Applied Mathematics, Tsinghua University\\
\footnotesize $^{4}$ Beijing Institute of Mathematical Sciences and Applications\\
\footnotesize $^{5}$ Yau Laboratory Alliance for Mathematics and Artificial Intelligence\\
}
\date{}

\begin{document}
\maketitle
\vspace{-12mm}
\begingroup
\renewcommand{\baselinestretch}{1.02}\normalsize

\begin{abstract}
We give new quantum algorithms for projected linear systems and linear ordinary differential equations (ODEs).
Our main idea is to amplify the target component of the solution and use residual correction to achieve additive query complexity.
For $x=B^{-1}b$ and an orthogonal projection $\Pi$, we prepare a state proportional to $\Pi x$ to error $\eps$.
The matrix and initial-state query complexities are
\[
 Q_B=O\!\left(\norm{\Pi B^{-1}}\frac{\norm{x}}{\norm{\Pi x}}
       +\norm{B^{-1}}\log\frac1\eps\right),\quad
 Q_b=O\!\left(\frac{\norm{\Pi B^{-1}}}{\norm{\Pi x}}\right).
\]
For the time-independent linear ODE $u'(t)=-Au(t)$,
the corresponding query complexities for preparing the
normalized final state $u(T)/\norm{u(T)}$ are
\[
\begin{aligned}
 Q_A=O\!\left(\alpha T
 \max_{0\le t\le T}\norm{e^{-tA}}
 \left(\frac{\max_{0\le t\le T}\norm{u(t)}}{\norm{u(T)}}
 +\log\frac1\eps\right)\right),\quad
 Q_0=O\!\left(\frac{\max_{0\le t\le T}\norm{e^{-tA}}}
 {\norm{u(T)}}\right),
\end{aligned}
\]
where $\alpha$ is the normalization factor of the
block-encoding of $A$.
We obtain similar query bounds for time-dependent linear ODEs.
Neither ODE algorithm requires contractivity or diagonalizability.
In all three algorithms, the dependence on the norm ratio and $\log(1/\eps)$ is additive in the matrix query bound, while the initial-state query bound is independent of $\eps$.
\end{abstract}

\renewcommand{\baselinestretch}{1.00}\small
\let\ToCaddvspace\addvspace
\renewcommand{\addvspace}[1]{\ToCaddvspace{0.55em}}
\newpage
\tableofcontents
\endgroup
\newpage

\section{Introduction}\label{sec:intro}

Quantum computers process information differently from classical computers. It is important to understand how efficiently they can solve problems in scientific computing.
Quantum linear system algorithms (QLSAs), starting with the algorithm of Harrow, Hassidim, and Lloyd, prepare a state proportional to the solution $B^{-1}b$ of $Bx=b$~\cite{hhl,ambainis,cks,cgj,sso,anlin,lintong,costa,cmp,jlp,cr,dalzell,lowsu,liqlsa,dls,shang,yyzlc,yyzsch,gjl,brsl}.
Quantum singular value transformation (QSVT) provides a general method for matrix inversion~\cite{qsvt}.
Low and Su~\cite{lowsu} achieved optimal query complexity for initial state preparation and nearly optimal query complexity for matrix access.
Given a constant-factor estimate of the solution norm, Gao, Ji, and Liu~\cite{gjl} subsequently established matching upper and lower bounds for both query complexities simultaneously, thereby settling the problem of simultaneous query optimality for quantum linear systems in the block-encoding model.

In many applications, however, we need only part of the solution. Given an orthogonal projection $\Pi$, we call the preparation of a state proportional to $\Pi B^{-1}b$ the \emph{projected linear system problem}.
If we prepare the full solution first, the amplitude of the desired component is $\norm{\Pi B^{-1}b}/\norm{B^{-1}b}$, which can be very small.

Linear ordinary differential equations (ODEs) provide a natural example.
Several algorithms apply a QLSA to the linear system obtained by discretizing the ODE~\cite{bcow,clspec,krovi}.
The output can contain a history state that encodes approximate solutions at successive times, much as a Feynman--Kitaev history state encodes the successive steps of a quantum circuit~\cite{feynman,ksv}.
Extracting the terminal state from this history state amounts to projecting onto the blocks corresponding to the final time.
Other approaches include time marching~\cite{flt}, the linear combination of Hamiltonian simulation (LCHS) for contractive evolution~\cite{all,acl,acly,infinitelchs,lowsomma,randomlchs,liangliu,aat,nyoptimal}, and Schr\"odingerisation~\cite{jly,jlytechnical}.
Low and Su~\cite{lowsu} applied their QLSA to time-independent ODEs, and Low~\cite{mqsp} used multivariate quantum signal processing (MQSP) to treat general time-dependent equations.
For a solution $u$ and target error $\eps$, the matrix query bound of MQSP based on the maximum solution norm contains the factor
\[
\frac{\max_{0\le t\le T}\norm{u(t)}}{\norm{u(T)}}\log\frac1\eps.
\]
For contractive evolution, the LCHS method \cite{lowsomma} also contains the multiplicative factor $\frac{1}{\norm{u(T)}}\log\frac{1}{\norm{u(T)}\eps}$.

In this paper, we propose a new QLSA for projected linear systems.
Unlike the algorithm of Gao, Ji, and Liu~\cite{gjl} and earlier QLSAs for the full solution~\cite{costa,dalzell,lowsu}, our algorithm incorporates $\Pi$ into the linear system to amplify the target component before applying residual correction.
Our algorithm does not use quantum transducers~\cite{bjy}, yet for $\Pi=I$ it attains both optimal query bounds of Gao, Ji, and Liu.
For general $\Pi$, its matrix query complexity is additive in the norm ratio $\norm{B^{-1}b}/\norm{\Pi B^{-1}b}$ and $\log(1/\eps)$.
As applications of this algorithm, we develop quantum algorithms for both time-independent and time-dependent linear ODEs.
For both classes of ODEs, we replace the above product in the matrix query bound by the sum
\[
\frac{\max_{0\le t\le T}\norm{u(t)}}{\norm{u(T)}}+\log\frac1\eps.
\]
In all three algorithms, the number of initial state queries is independent of $\eps$.
We also bound the numbers of elementary gates and qubits in these algorithms.

\subsection{Problems and main results}\label{sec:results}
In all three cases, the algorithm prepares the normalized target vector to Euclidean error at most $\eps$ with probability at least $2/3$. We count queries to the matrix block-encoding oracle and to the state preparation oracle separately.

\begin{result}[{Projected linear systems, \hyperref[thm:proj]{Theorem~\ref*{thm:proj}}}]\label{res:proj}
Let $B$ be invertible with a block-encoding of normalization factor $1$ and $\Pi$ be an orthogonal projection. Suppose $\norm b=1$. Given $1\le r,\kappa_\Pi\le\kappa$ and $r_\Pi$ satisfying
\[
 \norm{B^{-1}}\le\kappa,\qquad \norm{\Pi B^{-1}}\le\kappa_\Pi,\qquad
 \norm{B^{-1}b}\le r,\qquad 0<r_\Pi\le\norm{\Pi B^{-1}b}\le 3r_\Pi,
\]
we can prepare the normalized projected solution $\Pi B^{-1}b$ using
\[
 Q_B=O\left(\kappa_\Pi\frac{r}{\norm{\Pi B^{-1}b}}+\kappa \log(1/\eps)\right),\qquad
 Q_b=O\left(\frac{\kappa_\Pi}{\norm{\Pi B^{-1}b}}\right).
\]
\end{result}

If the block-encoding of $B$ has normalization factor $\alpha$, we may replace $B$ by $B/\alpha$ without loss of generality, since this only scales the projected solution by $\alpha$ and leaves its normalized state unchanged.
The largest change in the target component under a unit perturbation of $b$ is $\norm{\Pi B^{-1}}$, which can be much smaller than $\norm{B^{-1}}$.

Consider $u'(t)=-A(t)u(t)$ with $\norm{u(0)}=1$. Let $\mathcal U(t,s)$ denote the propagator from $s$ to $t$, and let $\alpha$ be the block-encoding normalization factor for $A(t)$. Suppose we know bounds $M_u\le M$ and an estimate $r_T$ satisfying
\[
 \sup_{0\le s\le t\le T}\norm{\mathcal U(t,s)}\le M,\qquad
 \max_{0\le t\le T}\norm{u(t)}\le M_u,\qquad
 0<r_T\le \norm{u(T)}\le 2r_T.
\]
Our goal is to prepare $u(T)/\norm{u(T)}$.

\begin{result}[{Time-independent linear ODEs, \hyperref[thm]{Theorem~\ref*{thm}}}]\label{res:const}
If $A(t)=A$, then $\mathcal U(t,s)=e^{-(t-s)A}$. The matrix and initial state query counts are
\[
 Q_A=O\left(\alpha TM\left(\frac{M_u}{\norm{u(T)}}+\log(1/\eps)\right)\right),\qquad Q_0=O(M/\norm{u(T)}).
\]
\end{result}

\begin{result}[{Time-dependent linear ODEs, \hyperref[thm:td]{Theorem~\ref*{thm:td}}}]\label{res:time}
Suppose we know a bound on the total variation of $A(t)$ and can query its block-encoding in superposition over time indices. Given $\sup_{0\le s\le T}\norm{\mathcal U(T,s)}\le M_T\le M$, we have
\[
 Q_A=O\left(\alpha T\left(M_T \frac{M_u}{\norm{u(T)}}+M \log(1/\eps)\right)\right),\qquad Q_0=O(M_T/\norm{u(T)}).
\]
\end{result}

Neither result requires contractivity or diagonalizability. In Result~\ref{res:time}, matrices at different times need not commute. We may always take $M_T=M$, but propagation to the final time alone can have a much smaller norm. Under the contractivity condition $A(t)+A(t)^\dagger\succeq0$, we may take $M=M_T=M_u=1$, giving
\[
 Q_A=O\big(\alpha T(1/\norm{u(T)}+\log(1/\eps))\big),\qquad Q_0=O(1/\norm{u(T)}).
\]

\subsection{Technical overview}\label{sec:overview}

We outline the four main techniques used in our algorithms.
Techniques~1 and~2 give a simplified algorithm for projected linear systems with an additive matrix query bound (Section~\ref{sec:simple}).
Technique~3 further reduces initial state queries while preserving this additive dependence (Section~\ref{sec:faster}).
Together, these three techniques yield Result~\ref{res:proj}.
Finally, we use Technique~4 to reduce both classes of linear ODEs to projected linear systems, obtaining Results~\ref{res:const} and~\ref{res:time} in Sections~\ref{sec:const} and~\ref{sec:time}, respectively.

\parthead{\hyperref[tech:target]{1. Target component amplification}}
Suppose we want the last block of $x=B^{-1}b$. Dividing the last block column of $B$ by $\sigma$ multiplies this block of the solution by $\sigma$ and leaves the others unchanged. For a general projection, we replace $B$ by $B_\sigma=B(I-\Pi+\Pi/\sigma)$. Taking $\sigma$ of order $r/r_\Pi$ makes the target component a constant fraction of the new solution in norm. The difficulty is that $\norm{B_\sigma^{-1}}$ may also increase. Solving the new system directly to high precision can therefore be expensive.

\parthead{\hyperref[tech:residual]{2. Residual correction}}
Let the vector $v$ approximate a scaled solution $cB_\sigma^{-1}b$. For any such $v$ we have
\[
 c\Pi B_\sigma^{-1}b
 =\Pi v-\sigma\Pi B^{-1}(B_\sigma v-cb).
\]
Thus only the original matrix $B$ needs to be inverted to high precision. We seek a $v$ with a residual small enough to offset the factor $\sigma\norm{B^{-1}}$. Direct subtraction would give this residual very little amplitude. We construct an augmented matrix with a kernel vector whose first block is the solution. A polynomial approximation to the kernel projection gives the coarse approximation $v$. A related odd polynomial allows us to prepare the amplified residual directly.

\parthead{\hyperref[tech:sv]{3. Reducing initial state queries}}
The augmented matrix factors into a matrix independent of $b$ and a projection that depends on $b$. We use QSVT to amplify the small singular values of the first factor without changing its kernel. This step uses only matrix queries and reduces the number of calls to the second factor.

\parthead{4. From \hyperref[tech:taylor]{time-independent} and \hyperref[tech:volterra]{time-dependent} ODEs to projected linear systems}
We divide $[0,T]$ into $\tau$ time segments and write the
discretized ODE as a linear system $Bx=b$.
The solution $x$ contains approximations to $u(t)$ at all
segment boundaries. Since we need only the final state,
we choose $\Pi$ to project onto the block corresponding
to time $T$.
The key is to keep the number of initial state queries
independent of $\tau$.
By Result~\ref{res:proj}, this number depends on the ratio
\[
 \frac{\norm{\Pi B^{-1}}}{\norm{\Pi B^{-1}b}}.
\]
In our construction, the numerator is $O(\sqrt{\tau}M_T)$.
We scale the initial value in the linear system by a factor
of order $\sqrt{\tau}$, so that the denominator is
$\Theta(\sqrt{\tau}\,\norm{u(T)})$.
The factors of $\sqrt{\tau}$ thus cancel.
For constant $A$, we use a weighted Taylor discretization.
For time-dependent $A(t)$, we use Low's Volterra
discretization~\cite{mqsp}.
In both cases, improving the approximation within each
segment does not increase the above norm bound.

\subsection{Related work and comparison of query bounds}\label{sec:comparison}

\parthead{Linear systems}
The HHL algorithm~\cite{hhl} uses phase estimation. Childs, Kothari, and Somma~\cite{cks} obtained polylogarithmic dependence on $1/\eps$ by approximating the reciprocal with Fourier or Chebyshev series. Discrete adiabatic evolution~\cite{costa} and kernel reflection~\cite{dalzell} give the optimal $O(\kappa \log(1/\eps))$ matrix query bound.
Low and Su~\cite{lowsu} achieved the optimal initial-state query complexity using variable-time amplitude amplification. Gao, Ji, and Liu~\cite{gjl} achieved both optimal
query bounds by using quantum transducers~\cite{bjy} for state preparation and only matrix queries for precision refinement.
The truncation-based QLSA of Dalzell, Li, and Su~\cite{dls} uses an upper bound on an effective condition number that depends on $b$ and $\eps$.
Our goal is to prepare a state proportional to $\Pi B^{-1}b$, where the orthogonal projection $\Pi$ selects the target components of the solution to $Bx=b$.
For $\Pi=I$, our method recovers both optimal query bounds of Gao, Ji, and Liu~\cite{gjl},
\(Q_B=O\!\left(\kappa\log(1/\eps)\right)\) and \(
 Q_b=O\!\left(\frac{\kappa}{\norm{B^{-1}b}}\right).
\)

\parthead{Projected linear systems}
Let $x=B^{-1}b$ and $R_\Pi=\norm{x}/\norm{\Pi x}$.
A direct approach is to prepare $x/\norm{x}$ with a QLSA and then use amplitude amplification~\cite{aa} to extract $\Pi x/\norm{\Pi x}$.
For this comparison, assume $\norm{x}\le r\le 2\norm{x}$ to supply the estimate required by Gao, Ji, and Liu~\cite{gjl}.
Result~\ref{res:proj} itself requires only an upper bound on $\norm{x}$.
An error $\delta$ in the full solution state gives an error of at most $2R_\Pi\delta$ after projection and normalization, so we take $\delta=\eps r_\Pi/(2r)=\Theta(\eps/R_\Pi)$.
The target amplitude is then $\Theta(1/R_\Pi)$, and amplification uses $O(R_\Pi)$ calls to the QLSA and its inverse.
For the Low--Su bound, let $L_x=1+\log(\kappa/\norm{x})$.

\begin{table}[htbp]
\centering
\caption{Query bounds for projected linear systems.}\label{tab:proj}
\smallskip
\small
\renewcommand{\arraystretch}{1.25}
\begin{tabular*}{\linewidth}{@{\extracolsep{\fill}}lcc@{}}
\toprule
Method & Matrix queries $Q_B$ & Initial state queries $Q_b$ \\
\midrule
Costa et al.~\cite{costa} or Dalzell~\cite{dalzell}, then amplification &
 $O(\kappa R_\Pi\log(R_\Pi/\eps))$ & $O(\kappa R_\Pi\log(R_\Pi/\eps))$ \\
Low and Su~\cite[Theorem~2]{lowsu}, then amplification &
 $O(\kappa R_\Pi L_x\log(L_x R_\Pi/\eps))$ & $O(\kappa/\norm{\Pi x})$ \\
Gao, Ji, and Liu~\cite{gjl}, then amplification &
 $O(\kappa R_\Pi\log(R_\Pi/\eps))$ & $O(\kappa/\norm{\Pi x})$ \\
Result~\ref{res:proj} &
 $O(\kappa_\Pi R_\Pi+\kappa\log(1/\eps))$ & $O(\kappa_\Pi/\norm{\Pi x})$ \\
\bottomrule
\end{tabular*}
\end{table}
\noindent
Even with the simultaneously optimal QLSA of Gao, Ji, and Liu, this approach multiplies the precision cost $\kappa\log(1/\eps)$ by $R_\Pi$.
In Result~\ref{res:proj}, the two contributions are additive, and $\kappa_\Pi$ replaces $\kappa$ in the initial state query bound.

\parthead{Linear ODEs}
Taylor and Dyson series yield linear systems for time-independent and time-dependent equations, respectively~\cite{bcow,krovi,bcdyson}. Low and Su~\cite{lowsu} used block preconditioning to reduce the initial state cost. For contractive evolution, LCHS represents the propagator as a linear combination of unitary evolutions~\cite{all,lowsomma}. MQSP gives separate query bounds even for noncontractive, time-dependent equations~\cite{mqsp}.

Table~\ref{tab:ode} compares the costs of preparing the normalized final state for $\alpha T\ge1$. We use the peak bound $M_u$ for MQSP. Low also gives refined bounds using a mean-square solution norm or bounds on individual propagators~\cite[Section~6.4]{mqsp}. 

\begin{table}[t]
\centering
\caption{Query bounds for linear ODEs. We omit $O(\cdot)$ in the entries and use $R=M_u/r_T=\Theta(M_u/\norm{u(T)})$ and $L=1+\log(M/\norm{u(T)})$.}\label{tab:ode}
\smallskip
\small
\renewcommand{\arraystretch}{1.13}
\begin{tabular*}{\linewidth}{@{\extracolsep{\fill}}lcc@{}}
\toprule
Method & Matrix queries $Q_A$ & Initial state queries $Q_0$ \\
\midrule
\multicolumn{3}{@{}l}{\emph{General evolution}}\\
Low--Su~\cite{lowsu}, constant $A$ &
 $\alpha T M R\,L\log(L/\eps)\log(\alpha T/\eps)$ & $M/\norm{u(T)}$\\
MQSP~\cite[Theorem~6.12]{mqsp} & $\alpha T M R \log(1/\eps)$ & $M/\norm{u(T)}$\\
Result~\ref{res:const}, constant $A$ & $\alpha T M(R+\log(1/\eps))$ & $M/\norm{u(T)}$\\
Result~\ref{res:time}, varying $A(t)$ & $\alpha T(M_T R+M \log(1/\eps))$ & $M_T/\norm{u(T)}$\\
\midrule
\multicolumn{3}{@{}l}{\emph{Contractive evolution, constant $A$ with $A+A^\dagger\succeq0$} ($M=M_u=1$)}\\
LCHS~\cite{lowsomma} & $(\alpha T/\norm{u(T)})\log(1/(\eps\norm{u(T)}))$ & $1/\norm{u(T)}$\\
Low--Su~\cite{lowsu}, constant $A$ & $(\alpha T/\norm{u(T)})L\log(L/\eps)\log(\alpha T/\eps)$ & $1/\norm{u(T)}$\\
MQSP~\cite{mqsp} & $(\alpha T/\norm{u(T)})\log(1/\eps)$ & $1/\norm{u(T)}$\\
Result~\ref{res:const} & $\alpha T(1/\norm{u(T)}+\log(1/\eps))$ & $1/\norm{u(T)}$\\
\bottomrule
\end{tabular*}
\end{table}

The time-marching method~\cite[Theorem~8]{flt} uses $\widetilde O((\alpha T)^2 Q)$ matrix queries and $O(Q)$ initial state queries, where the tilde hides logarithmic factors and
\[
 Q=\frac{1}{\norm{u(T)}}\prod_j\norm{\mathcal U(t_j,t_{j-1})},\qquad
 t_j-t_{j-1}\le 1/(2\alpha).
\]
Their amplification factors depend on the short-time propagator norms~\cite[Lemma~2 and Theorem~4]{flt}.
To compare the norm factors, suppose we have coherent access to a real function $c(t)$ that is constant on each segment and satisfies
$\int_{t_{j-1}}^{t_j}c(t)\,\dd t=\ln\norm{\mathcal U(t_j,t_{j-1})}$.
The shift $A(t)\mapsto A(t)+c(t)I$ preserves the normalized state and gives final norm $1/Q$. The propagator on each full segment now has norm one. Since $|c(t)|\le\alpha$, we can use normalization $2\alpha$. An interval contains at most two partial segments, each contributing at most $e$, so $M=M_u=e^2$ suffice. With the shifted norm estimate, Result~\ref{res:time} gives $O(\alpha T(Q+\log(1/\eps)))$ matrix queries and $O(Q)$ initial state queries. For constant $A$ on a uniform mesh, one scalar shift suffices.

\subsection{Discussion and open problems}\label{sec:discussion}

\parthead{Lower bounds}
For ordinary linear systems, a single algorithm can attain both optimal query bounds~\cite{gjl}.
For a Lipschitz-continuous time-dependent Hamiltonian $H(t)$ with $\norm{H(t)}\le\alpha$, Chen, Gao, Wang, and Zhou~\cite{cgwz} achieved the optimal simulation cost of
\[
 \Theta\!\left(\alpha T+
 \frac{\log(1/\eps)}{\log\!\bigl(e+\log(1/\eps)/(\alpha T)\bigr)}\right)
\]
queries in the $\mathrm{HAM\text{-}T}$ model.
For linear ODEs, lower bounds are known in special cases~\cite{alwz,lowsomma}.
Do the norm assumptions in Results~\ref{res:proj}--\ref{res:time} imply matching joint lower bounds?
Can more initial state queries reduce the number of matrix queries?

Two observations suggest that the additive dependence on time and precision in Hamiltonian simulation may fail for linear ODEs.
First, to study the cost of block-encoding $e^{-TA}$ for $A\succeq0$, Low and Somma~\cite[Section~7]{lowsomma} considered approximating $e^{-\alpha T x}$ on $[0,1]$ by a polynomial bounded in absolute value by a fixed constant $C>1$ on $[-1,1]$.
Their numerical results suggest that the optimal degree is of order $\alpha T\log(1/\eps)$.
Second, for general linear systems, the optimal worst-case matrix query complexity is $\Theta(\kappa\log(1/\eps))$~\cite{gjl}.
We conjecture that $O(\alpha T+\log(1/\eps))$ matrix queries do not suffice in general.

\parthead{Quantum transducers}
Our QLSA uses singular value amplification to reduce the number of initial state queries without relying on quantum transducers.
It remains open whether a transducer-based approach to state preparation, as used by Gao, Ji, and Liu~\cite{gjl} for $\Pi=I$, can attain both query bounds in Result~\ref{res:proj} simultaneously for arbitrary $\Pi$ under the same assumptions.

\parthead{Dependence on the trajectory}
A large transient may last only a short time. Can we replace $TM$ by a bound involving $\int_0^T\norm{e^{-tA}}\,\dd t$ for constant $A$, while retaining the additive dependence on the norm ratio and $\log(1/\eps)$?
Such an improvement may require additional assumptions, such as access to short-time propagator norms as in time marching~\cite{flt}.

\parthead{Extensions and applications}
For nonlinear equations, can we use a similar projection to extract the original variables from the first block of a Carleman linearization~\cite{carleman,afjllw,lisde}? Since quantum algorithms based on Carleman linearization typically apply a QLSA to the resulting discretized linear system and then extract the original variables at the final time, our projected QLSA may reduce the query complexity of solving nonlinear ODEs.

Can we apply our method to other quantum singular value transformation~\cite{qsvt} and quantum eigenvalue transformation problems~\cite{lchm,nyweyl}, and can we find applications in projected matrix functions and matrix equation problems~\cite{signembedding,riccati}?

\subsection{Organization of the paper}
Section~\ref{sec:prelim} reviews the main tools. Sections~\ref{sec:proj}, \ref{sec:const}, and~\ref{sec:time} give the algorithms for projected linear systems, time-independent ODEs, and time-dependent ODEs. Appendices~\ref{app:poly}--\ref{app:td-mat} contain the auxiliary proofs.

\section{Preliminaries}\label{sec:prelim}
\subsection{Block-encodings and quantum singular value transformation}\label{sec:be}
Unless otherwise stated, we use the Euclidean norm for vectors and the induced operator norm for matrices.

\parthead{Block-encodings}
Let $C$ be a square matrix. If a unitary $U_C$ satisfies
\[
 \norm{C-\gamma(\langle0^a|\otimes I)U_C(|0^a\rangle\otimes I)}\le\delta ,
\]
we call it a $(\gamma,a,\delta)$-block-encoding of $C$ and write $U_C\in(\gamma,a,\delta)\BE(C)$. Here $\gamma>0$ is the normalization factor, $a$ is the number of ancilla qubits, and $\delta\ge0$ is the absolute error. We call the block-encoding exact if $\delta=0$.

We next give block-encodings of matrix products and linear combinations.

\begin{lemma}[{Block-encoding of a matrix product~\normalfont\cite[Section~2.2]{dlx}}]\label{lem:be-prod}
Let $A,B\in\mathbb C^{N\times N}$, and suppose we are given
\(
 U_A\in(\alpha_1,a_1,\delta_1)\BE(A),\allowbreak\
 U_B\in(\alpha_2,a_2,\delta_2)\BE(B).
\)
By applying $U_B$ and then $U_A$ once each, with an all-zero check on $\min\{a_1,a_2\}$ ancilla qubits between the two calls, we can implement
\[
 U_{AB}\in\bigl(\alpha_1\alpha_2,\,\max\{a_1,a_2\}+1,\,
 \alpha_2\delta_1+\alpha_1\delta_2+\delta_1\delta_2\bigr)\BE(AB).
\]
\end{lemma}
For square matrices $A$ and $B$ of orders $N_1$ and $N_2$, respectively, we have $A\otimes B=(I_{N_1}\otimes B)(A\otimes I_{N_2})$. Thus, we obtain a block-encoding of the tensor product by applying $U_A$ and $U_B$ to the two data registers and reusing the ancilla qubits as in Lemma~\ref{lem:be-prod}~\cite[Appendix~A]{dlx}.

\begin{lemma}[{Block-encoding of a linear combination (LCU)~\normalfont\cite[Lemma~52]{qsvt}}]\label{lem:be-lcu}
Let $A=\sum_{j=0}^{s-1}c_jA_j$, where the $A_j$ are square matrices of the same order, $c_j>0$, and
$U_j\in(\alpha_j,a,\delta_j)\BE(A_j)$. If the numbers of ancilla qubits differ, we can pad the registers to a common size $a$. Write
\(
 \alpha=\sum_{j=0}^{s-1}c_j\alpha_j,\ b=\lceil\log_2 s\rceil .
\)
Choose a unitary $V$ on $b$ label qubits and define a unitary $U$ that applies $U_j$ according to the label, so that
\[
 V|0^b\rangle=\frac1{\sqrt\alpha}\sum_{j=0}^{s-1}\sqrt{c_j\alpha_j}\,|j\rangle,\qquad
 U=\sum_{j=0}^{2^b-1}|j\rangle\langle j|\otimes U_j .
\]
Here we set $U_j=I$ for $s\le j<2^b$. Then
\[
 (V^\dagger\otimes I)U(V\otimes I)
 \in\left(\alpha,\,a+b,\,\sum_{j=0}^{s-1}c_j\delta_j\right)\BE(A).
\]
\end{lemma}

\parthead{Singular value transformation}
Let $Z$ have the singular value decomposition $Z=U\Sigma V^\dagger=\sum_{i=1}^l\sigma_i u_iv_i^\dagger$, where $\sigma_i>0$, $\mathrm{rank}\ Z=l$, and both $U$ and $V$ are unitary. For a real polynomial $p$, we use the convention
\begin{equation}\label{sv}
 p^{(\sv)}(Z)=
 \begin{cases}
 \displaystyle\sum_{i=1}^l p(\sigma_i)u_iv_i^\dagger=Up(\Sigma)V^\dagger, & p\ \text{odd},\\[4pt]
 \displaystyle\sum_{i=1}^l p(\sigma_i)v_iv_i^\dagger+p(0)\Pi_{\ker Z}
 =Vp(|\Sigma|)V^\dagger=p(|Z|), & p\ \text{even},
 \end{cases}
\end{equation}
where $|Z|=(Z^\dagger Z)^{1/2}$ and $\Pi_{\ker Z}$ is the orthogonal projection onto the kernel of $Z$. If $\Sigma$ is rectangular, we obtain $p(\Sigma)$ by applying $p$ to the entries on the main diagonal of $\Sigma$. If $p$ is even, then $(s p(s))^{(\sv)}(Z)=Zp(|Z|)$.

Let $P_{\rm in}$ and $P_{\rm out}$ be the orthogonal projections onto the input and output subspaces, respectively, and let $Z=P_{\rm out}\mathcal U P_{\rm in}$ for a unitary $\mathcal U$. Suppose that $p$ is a real odd or even polynomial with $|p|\le1$ on $[-1,1]$. Quantum singular value transformation (QSVT)~\cite[Corollary~18]{qsvt} gives a unitary $U_p$ such that, for every $v\in\ran P_{\rm in}$,
\[
 p^{(\sv)}(Z)v=
 \begin{cases}
 (\langle0|\otimes P_{\rm out})U_p(|0\rangle\otimes v),& p\ \text{odd},\\
 (\langle0|\otimes P_{\rm in})U_p(|0\rangle\otimes v),& p\ \text{even}.
 \end{cases}
\]
Implementing $U_p$ requires one ancilla qubit, two Hadamard gates, and a total of $\deg p$ calls to $\mathcal{U}$ and its adjoint. It also requires $\lfloor \deg p/2 \rfloor$ phase rotations for $P_{\mathrm{in}}$ and $\lceil \deg p/2 \rceil$ for $P_{\mathrm{out}}$, each of the form
\[
e^{\mathrm{i}\theta \sigma_z \otimes (2P-I)},
\]
where $\sigma_z$ is the Pauli $Z$ matrix acting on the ancilla qubit. We count the cost of these phase rotations separately in each application.

\subsection{Matrix inversion and linear systems}\label{sec:inverse}
\begin{lemma}[{Matrix inversion~\normalfont\cite[Corollary~18 and Theorem~41]{qsvt}}]\label{lem:qsvtinv}
Let $C$ be an invertible square matrix and let $\Gamma\ge\norm{C^{-1}}$. Given an exact block-encoding $U_C\in(\gamma,a,0)\BE(C)$, for any $0<\delta<1/2$ we can use QSVT to construct a unitary $U_{\rm inv}$ such that
\[
 U_{\rm inv}\in(2\Gamma,a+2,\delta)\BE(C^{-1}).
\]
The total query count for $U_C$ and its adjoint and the additional elementary gate count are, respectively,
\[
 O\!\left(\gamma\Gamma\log\left(2+\frac{\Gamma}{\delta}\right)\right),\qquad
 O\!\left((a+1)\gamma\Gamma\log\left(2+\frac{\Gamma}{\delta}\right)\right).
\]
\end{lemma}

\begin{lemma}[{Quantum linear system algorithm~\normalfont\cite[Theorem~5.7]{gjl}}]\label{lem:qlsa}
Let $C\in\mathbb C^{N\times N}$ be invertible and let $b\in\mathbb C^N$ be a unit vector. We are given $U_C\in(\gamma,a,0)\BE(C)$ and a unitary $U_b$ satisfying $U_b|0\rangle=|b\rangle$. We may also use their controlled versions and adjoints. Suppose that we know $\kappa\ge2$ and an estimate $s_b$ satisfying
\[
 \gamma\norm{C^{-1}}\le\kappa,\qquad
 \tfrac12\gamma\norm{C^{-1}b}\le s_b\le2\gamma\norm{C^{-1}b}.
\]
For any $0<\delta<1/2$, there is a quantum algorithm that, with probability at least $2/3$, prepares a state satisfying $\norm{|\widetilde x\rangle-C^{-1}b/\norm{C^{-1}b}}\le\delta$. The numbers of queries to $U_C$ and $U_b$ are, respectively,
\[
 O(\kappa\log(1/\delta)),\qquad O\left(\frac{\kappa}{\gamma\norm{C^{-1}b}}\right).
\]
Excluding the cost of implementing the input unitaries, the numbers of elementary gates and qubits are, respectively,
\[
 O\!\left(\kappa(a+1)\log\frac1\delta
   +\frac{\kappa(1+\log N)}{\gamma\norm{C^{-1}b}}\right),\qquad
 O(\log N+a+\log\kappa).
\]
\end{lemma}

\subsection{Polynomial approximation}
Let $\odd{x}$ denote the smallest positive odd integer greater than or equal to $x$. We use the following polynomial approximation lemmas, proved in Appendix~\ref{app:poly}. Readers may skip this subsection on a first reading and return to the lemmas as they arise in the algorithms.

\begin{lemma}[\hyperlink{proof-lem:p}{Approximation of the indicator function $I_{\{0\}}$}]\label{lem:p}
For any positive integer $n$, let
\[
 p_n(s)=\left(\frac{\sin(n\arcsin s)}{ns}\right)^2\quad(0<|s|\le1),\qquad p_n(0)=1 .
\]
Then $p_n$ is a real even polynomial of degree $2n-2$ satisfying $0\le p_n(s)\le1$ on $[-1,1]$.
\end{lemma}

\begin{lemma}[\hyperlink{proof-lem:f}{Singular value amplification}]\label{lem:f}
Let $0<\Delta\le3/35$. There exists a real odd polynomial $f$ satisfying
\begin{equation}\label{fcond}
 |f(s)|\le1\quad(|s|\le1),\qquad f(s)\ge c_1=\frac49\quad(\Delta\le s\le1),
 \qquad \deg f=\odd{\frac7{8\Delta}}<\frac7{8\Delta}+2 .
\end{equation}
Moreover, we can choose $f$ to be increasing and concave on $[0,2\Delta]$ and to satisfy $f(s)\ge20/31$ on $[2\Delta,1]$.
\end{lemma}

\begin{lemma}[\hyperlink{proof-lem:h}{Approximation of the reciprocal}]\label{lem:h}
Let $\kappa>1$, $0<\xi<1$, and $11/10\le C_*\le9/4$. There exists a real odd polynomial $h_\kappa$ (with the dependence on $\xi$ and $C_*$ suppressed) such that
\begin{equation}\label{hcond}
 |h_\kappa(s)|\le1\quad(|s|\le1),\qquad
 |C_*\kappa s h_\kappa(s)-1|\le\xi\quad(1/\kappa\le |s|\le1),
\end{equation}
and its degree satisfies
\begin{equation}\label{hinvdeg}
 \deg h_\kappa<\frac{C_*}{C_*-1}\,\kappa\max\{9,\ln(1/\xi)\}+1 .
\end{equation}
\end{lemma}
\begin{remark}
Increasing $C_*$ lowers the degree bound for the reciprocal polynomial but requires a larger amplification factor for the residual in the algorithm below. We could therefore optimize $C_*$. Since this choice affects only constant factors, we take $C_*=2$ throughout the rest of the paper. For $0<\xi\le e^{-9}$, we then have
\begin{equation}\label{hfixed}
|2\kappa s h_\kappa(s)-1|\le\xi\quad(1/\kappa\le |s|\le1),\qquad
\deg h_\kappa<2\kappa\ln(1/\xi)+1 .
\end{equation}
\end{remark}

\section{A quantum algorithm for projected linear systems}\label{sec:proj}
\subsection{Problem statement}\label{sec:problem}
In the linear system $Bx=b$, suppose we partition the solution $x$ into $m+1$ blocks $x_0,\ldots,x_m$. If we are interested only in the last block $x_m$ of $x$, the quantum state we want to prepare is $x_m/\norm{x_m}$. With $\Pi=|m\rangle\langle m|\otimes I$, it suffices to prepare a state proportional to $\Pi B^{-1}b=|m\rangle\otimes x_m$. We now consider a general orthogonal projection $\Pi$.

\parthead{The target problem}
Let $B\in\mathbb C^{d_B\times d_B}$ be invertible, let $\norm b=1$, and let $\Pi=\Pi^\dagger=\Pi^2$ be a projection matrix. Given $0<\eps\le1/4$, assume that $\norm{\Pi B^{-1}b}>0$. Our goal is to prepare, with probability at least $2/3$, a pure state $|\psi\rangle$ satisfying
\begin{equation}\label{goal}
 \left\||\psi\rangle-\frac{\Pi B^{-1}b}{\norm{\Pi B^{-1}b}}\right\|\le\eps .
\end{equation}

\parthead{Query model and assumptions}
We are given $U_B\in(1,a_B,0)\BE(B)$ and a unitary satisfying $U_b|0\rangle=|b\rangle$. We denote the respective query counts by $Q_B,Q_b$. Each call to the adjoint of either unitary, to controlled~$U_B$, or to its adjoint counts as one query. We do not need controlled access to $U_b$.
If the given block-encoding has normalization factor $\alpha$, we divide the original matrix by $\alpha$ to obtain $B$.
Throughout this paper, we take arbitrary single-qubit gates and CNOT gates as elementary gates and assume that rotations can be implemented exactly.

We assume that an exact circuit for the reflection $I-2\Pi$ is known and uses $g_\Pi$ elementary gates and $O(1)$ ancilla qubits. For the example $\Pi=|m\rangle\langle m|\otimes I$ above, if the index register has $l$ qubits, several $X$ gates and one multi-controlled $Z$ gate suffice to change the sign of the component with index $m$. This requires only $O(l)$ elementary gates and one ancilla qubit~\cite[Corollary~7.4]{barenco}.

Assume that we know upper bounds $\kappa,\kappa_\Pi$ on the operator norms and estimates $r,r_\Pi$ of the solution norms satisfying
\begin{equation}\label{promises}
\begin{aligned}
 \norm{B^{-1}}&\le\kappa, &\norm{\Pi B^{-1}}&\le \kappa_\Pi,\\
 \norm{B^{-1}b}&\le r, &0<r_\Pi&\le \norm{\Pi B^{-1}b}\le3r_\Pi .
\end{aligned}
\end{equation}
We also require $1\le r,\kappa_\Pi\le\kappa$. If only $\kappa$ and $r_\Pi$ are known, we can take $r=\kappa_\Pi=\kappa$.

In Section~\ref{sec:simple}, we first present a simplified algorithm that achieves additive matrix query complexity. In Section~\ref{sec:faster}, we improve the method of Section~\ref{sec:simple} to reduce the number of initial state queries while retaining the additive bound on matrix queries. Only the improved algorithm needs to be run.

\subsection{A simplified algorithm using residual correction}\label{sec:simple}
\parthead{\phantomsection\label{tech:target}Target component amplification}
If we prepare a state proportional to $B^{-1}b$ directly, the probability of projecting onto $\ran\Pi$ is $\norm{\Pi B^{-1}b}^2/\norm{B^{-1}b}^2$. How can we make the norm of the component in $\ran\Pi$ comparable to the norm of the full solution? In the example where we want the last block, dividing the last block column of $B$ by $\sigma$ amplifies the last block of the solution by a factor of $\sigma$.
More generally, for any $\sigma\ge1$, let
\begin{equation}\label{columns}
 D_\sigma=I-\Pi+\sigma^{-1}\Pi,\qquad B_\sigma=BD_\sigma .
\end{equation}
Since $D_\sigma^{-1}=I-\Pi+\sigma\Pi$, we have
\begin{equation}\label{terminal}
 B_\sigma^{-1}=(I-\Pi)B^{-1}+\sigma\Pi B^{-1},\qquad
 \Pi B_\sigma^{-1}=\sigma\Pi B^{-1}.
\end{equation}

How far can we go with this amplification alone?
Consider applying the optimal QLSA of
Lemma~\ref{lem:qlsa} directly to $B_\sigma$.
Take
\[
 \sigma_0=\max\left\{\frac{r}{r_\Pi},
                      \frac{\kappa}{\kappa_\Pi}\right\}.
\]
Since the two components in~\eqref{terminal}
are orthogonal, we have
\[
 \norm{B_{\sigma_0}^{-1}}
 \le\sqrt{\kappa^2+\sigma_0^2\kappa_\Pi^2}
 \le\sqrt{2}\sigma_0\kappa_\Pi,\quad
\sigma_0r_\Pi\le\norm{B_{\sigma_0}^{-1}b}
 \le\sqrt{r^2+9\sigma_0^2r_\Pi^2}
 \le\sqrt{10}\sigma_0r_\Pi .
\]
Thus $2\sigma_0r_\Pi$ is a constant-factor estimate
of the solution norm satisfying Lemma~\ref{lem:qlsa}.
Moreover,
\[
 \norm{\Pi B_{\sigma_0}^{-1}b}
 \ge\sigma_0r_\Pi\ge r
 \ge\norm{(I-\Pi)B_{\sigma_0}^{-1}b}.
\]
Hence projecting the normalized solution onto
$\ran\Pi$ succeeds with probability at least $1/2$.
A block-encoding of $B_{\sigma_0}$ with normalization factor $1$ requires only one query to $U_B$.
Applying Lemma~\ref{lem:qlsa} with accuracy $\eps/4$,
followed by projection and a constant number of
repetitions, gives
\begin{equation}\label{directcost}
\begin{aligned}
 Q_B&=O\!\left(
 \left(\kappa+\kappa_\Pi\frac{r}{r_\Pi}\right)
 \log\frac1\eps\right),\\
 Q_b&=O\!\left(\frac{\kappa_\Pi}{r_\Pi}\right).
\end{aligned}
\end{equation}
The initial-state query bound already matches
Result~\ref{res:proj}. However, the amplification
cost $\kappa_\Pi r/r_\Pi$ is multiplied by
$\log(1/\eps)$ in the matrix query bound.
Can we remove this logarithmic factor?

\parthead{\phantomsection\label{tech:residual}Residual correction}
The main idea is to solve the amplified linear
system only approximately and then correct the
residual using the inverse of the original matrix
$B$. We first obtain an additive matrix query
bound and return to the number of initial-state
queries in Section~\ref{sec:faster}.

We choose the amplification factor so that the
target component has norm of order $r$, and then
scale the solution so that this component has
norm of order $1$. Set
\begin{equation}\label{fixed}
 \rho=\max\left\{11,\frac53 r\right\},\qquad \sigma=\frac{2\rho}{3r_\Pi},\qquad x=B_\sigma^{-1}b/\rho .
\end{equation}
Since $r_\Pi\le \norm{\Pi B^{-1}b}\le r$, we have $\sigma\ge10/9$. Thus, by~\eqref{terminal},
\begin{align}\label{xy}
 \norm{(I-\Pi)x}&=\|(I-\Pi)B^{-1}b/\rho\|\le\frac{r}{\rho}\le\frac35,\notag\\
 \norm{\Pi x}&=\frac{\sigma \norm{\Pi B^{-1}b}}{\rho}=\frac{2\norm{\Pi B^{-1}b}}{3r_\Pi}\in[2/3,2].
\end{align}
In the definition of $\rho$, we choose the constant $11$ so that $\Delta$ will satisfy the condition in Lemma~\ref{lem:f} when we apply it later.

For any vector $v$ of the same dimension as $x$ and any real number $t$, regard $v$ as an approximation to $tx$ with residual $B_\sigma v-tb/\rho$. By~\eqref{terminal},
\begin{equation}\label{simpleidea}
 t\Pi x=\Pi v-\Pi B_\sigma^{-1}(B_\sigma v-tb/\rho)
       =\Pi v-\sigma\Pi B^{-1}(B_\sigma v-tb/\rho).
\end{equation}
The first equality in~\eqref{simpleidea} follows from a single
step of classical iterative refinement with an exact solution
of the correction equation~\cite[Chapter~12]{higham2002},
followed by projection onto $\ran\Pi$.
The second equality allows us to compute the projected
correction using only the inverse of the original matrix $B$.
Suppose that we have prepared the approximate solution $v$ and the residual amplified by a factor of about $\sigma\kappa$. We can apply a normalized block-encoding of $B^{-1}$ to the amplified residual and then form a linear combination to obtain $t\Pi x$. Thus the approximate solution itself need not have accuracy $\eps$.

Let $\beta=1+\rho^{-1}$ and define the matrix $X$, the projection $P$, and the input vector $\phi$ by
\begin{equation}\label{X}
 X=\frac1\beta\begin{pmatrix}B_\sigma&-\rho^{-1}I\end{pmatrix},\qquad
 P=\begin{pmatrix}I&0\\0&bb^\dagger\end{pmatrix},\qquad
 \phi=\col0b .
\end{equation}
This choice of $\beta$ ensures that $\norm X\le(\norm{B_\sigma}+\rho^{-1})/\beta\le1$. The projection $P$ restricts the second component to the subspace spanned by $b$. Since $B_\sigma x=b/\rho$, we have
\[
 XP\col v{tb}=\frac1\beta(B_\sigma v-tb/\rho),\qquad
 \ker X\cap\ran P=\operatorname{span}\left\{\col xb\right\}.
\]

\parthead{Choosing the coarse approximation $v$}
First consider the ideal case. Let $I_{\{0\}}$ be the indicator function of the singleton $\{0\}$, so that $I_{\{0\}}(0)=1$ and, for $s\ne0$, $I_{\{0\}}(s)=0$. Applying this function to $|XP|$ gives the orthogonal projection onto $\ker(XP)$. Since $\ker(XP)=\ker P\oplus(\ker X\cap\ran P)$ and the vector $\phi\in\ran P$ is orthogonal to $\ker P$, we have
\begin{equation}\label{idealproj}
 I_{\{0\}}(|XP|)\phi
 =\Pi_{\ker(XP)}\phi
 =\frac{1}{1+\norm x^2}\col xb .
\end{equation}
The first block is now parallel to $x$, and the residual is exactly zero. This suggests choosing $v$ by approximating $I_{\{0\}}$ with a real even polynomial that QSVT can implement.

Consider the even polynomial $p_n$ in Lemma~\ref{lem:p}. By definition,
\[
p_n(0) = 1, \qquad 0 \leq p_n(s) \leq \min\left\{1, \frac{1}{n^2 s^2}\right\} \qquad (0 < |s| \leq 1).
\]
Thus, as $n$ increases, $p_n$ converges pointwise to the indicator function $I_{\{0\}}$. Set $c_2=4/3$. For any integer $n\ge5$, use $p_n$ in place of $I_{\{0\}}$ in~\eqref{idealproj} and define the vectors $v,w$ and the scalar $t$ by
\begin{equation}\label{pnXP}
 \col v{tb}=p_n(|XP|)\phi,\qquad
 w=c_2 n XP\col v{tb}=(c_2n s p_n(s))^{(\sv)}(XP)\phi .
\end{equation}
Here $w=\frac{c_2n}{\beta}(B_\sigma v-tb/\rho)$ is the amplified residual. For use in the next subsection, we replace $XP$ by a matrix $Z$ satisfying the following conditions.

In the following lemma, we prepare the approximate solution and the residual. The proof can be found in Appendix \ref{app:pair}.
\begin{lemma}\label{lem:pair}
Let $c_2=4/3$. For any integer $n\ge5$, we have
\[
 |c_2nsp_n(s)|\le1\qquad(-1\le s\le1).
\]
Let $Z$ be a contraction of the same size as $X$ satisfying $Z=ZP$ and $Z\bigl(\begin{smallmatrix}x\\b\end{smallmatrix}\bigr)=0$.
Define the vectors $v,w$ and the scalar $t$ by
\begin{equation}\label{pn}
\col v{tb}=p_n(|Z|)\phi,\qquad
w=c_2 n Z\col v{tb}=(c_2n s p_n(s))^{(\sv)}(Z)\phi .
\end{equation}
Then $\norm v,\norm w\le1$ and
\begin{equation}\label{tbound}
 t=\langle\phi,p_n(|Z|)\phi\rangle\ge\frac1{1+\norm x^2}.
\end{equation}
\end{lemma}

\Needspace{8\baselineskip}
We can use QSVT to prepare the two vectors in~\eqref{pn} separately. In the even polynomial branch, we need only the first block $v$. Since $0\le p_n(s)\le1$, the even polynomial $2p_n-1$ has absolute value at most $1$ on $[-1,1]$, and
\[
 (2p_n(|Z|)-I)\phi=2\col v{tb}-\col0b=\col{2v}{(2t-1)b}.
\]
Thus we use $2p_n-1$ to prepare $2v$ and still use $c_2nsp_n(s)$ to prepare $w$. This doubles the amplitude of $v$.

\parthead{The simplified algorithm and its complexity}
Take $Z=XP$ in Lemma~\ref{lem:pair}. Let
\[
 n=\left\lceil2\beta\sigma\kappa\right\rceil,\qquad
 \lambda=\frac{2\beta\sigma\kappa}{c_2 n}\le\frac34 .
\]
Since $2\beta\sigma\kappa=4(\rho+1)\kappa/(3r_\Pi)\ge16$, we have $n\ge5$. Substituting $w$ from~\eqref{pnXP} into~\eqref{simpleidea} gives
\[
 t\Pi x=\Pi v-\frac{\beta\sigma}{c_2n}\Pi B^{-1}w
       =\tfrac12\Pi(2v)-\lambda\Pi\frac{B^{-1}}{2\kappa}w .
\]

Set $\xi=\eps/64$. By Lemma~\ref{lem:qsvtinv}, we can use $U_B$ to construct a block-encoding of $B^{-1}$ satisfying
\(
 U_{\rm inv}\in(2\kappa,a_B+2,\kappa\xi)\BE(B^{-1}).
\)
Denote the upper left block of $U_{\rm inv}$ by $\widetilde R$. Then
$\norm{\widetilde R-B^{-1}/(2\kappa)}\le\xi/2$.
By Lemma~\ref{lem:be-lcu}, we prepare a label state with amplitudes
$(\sqrt{1/2},\sqrt\lambda)/\sqrt{1/2+\lambda}$
and, conditioned on the label, prepare $2v$ and $-\widetilde Rw$, respectively. We then uncompute the label state to obtain \(
\dfrac{\tfrac12(2v)-\lambda\widetilde Rw}{1/2+\lambda}.
\)
Finally, we need to apply $\Pi$. Let $H$ be the Hadamard gate. The identity
\begin{equation}\label{mark-projection}
 (H\otimes I)
 \begin{pmatrix}I&0\\0&I-2\Pi\end{pmatrix}
 (H\otimes I)
 =\begin{pmatrix}I-\Pi&\Pi\\\Pi&I-\Pi\end{pmatrix}
\end{equation}
shows that the lower left block is precisely $\Pi$. We initialize the flag qubit to $0$ and apply the circuit on the left-hand side of~\eqref{mark-projection}. Taking the component in which the flag is $1$ and the label and all other ancilla qubits are zero gives
\[
 \frac{\tfrac12\Pi(2v)-\lambda\Pi\widetilde Rw}{1/2+\lambda}.
\]
Since $\norm w\le1$, the numerator differs from $t\Pi x$ by at most $\lambda\xi/2$ in norm.
By~\eqref{terminal}, \[
\|x\|^2=\frac{\| (I-\Pi)B^{-1}b+\sigma\Pi B^{-1}b \|^2}{\rho^2}
\leq \frac{r^2+\sigma^2 \norm{\Pi B^{-1}b}^2}{\rho^2}\leq \frac{9}{25}+4.\]
By~\eqref{xy} and~\eqref{tbound}, $t\norm{\Pi x}\ge(2/3)/(1+9/25+4)>0.12$. Thus the success probability is bounded below by a positive constant independent of the problem size, and the error after normalization is less than $\eps$.

To prepare $2v,w$, we apply the singular value transformations corresponding to the polynomials $2p_n(s)-1$ and $c_2nsp_n(s)$ to $XP$. The matrix and initial state query counts are both $O(n)=O(\kappa r/r_\Pi)$. By Lemma~\ref{lem:qsvtinv}, applying $U_{\rm inv}$ to the already prepared $w$ requires only $O(\kappa\log(2+1/\xi))=O(\kappa\log(1/\eps))$ additional matrix queries. Thus the query complexity of this method is
\begin{equation}\label{simplecost}
 Q_B=O\!\left(\kappa\left(\frac{r}{r_\Pi}+\log\frac1\eps\right)\right),\qquad
 Q_b=O\!\left(\frac{\kappa r}{r_\Pi}\right).
\end{equation}
Since $1/r_\Pi\le3/\norm{\Pi B^{-1}b}$, we can replace $r_\Pi$ in~\eqref{simplecost} by $\norm{\Pi B^{-1}b}$. The matrix query bound is now additive, but the number of initial state queries is still large. In the next subsection we show how to reduce it.

\subsection{Reducing initial state queries by singular value amplification}\label{sec:faster}
In Section~\ref{sec:simple}, we prepare $\phi$ only once. The remaining initial state queries come from repeated uses of $P$. Can we amplify the residual first and then reduce $n$? Two observations help here. First, $X$ does not depend on $b$, so applying a singular value transformation to $X$ alone requires no queries to $U_b$. Second, we only need to bound the correction error after projection. This may allow us to replace $\kappa$ by $\kappa_\Pi$ both in the first term of the matrix query bound in~\eqref{simplecost} and in the initial state query bound.

\parthead{\phantomsection\label{tech:sv}Amplifying the residual}
To explain the choice of parameters, we retain $\rho,\sigma$ and $x=B_\sigma^{-1}b/\rho$ from~\eqref{fixed} and set
\begin{equation}\label{fast-param}
 \xi=\min\{\eps/2,e^{-9}\}.
\end{equation}
Section~\ref{sec:analysis} explains how we choose $\rho,\sigma$ and the other parameters. Let
\begin{equation}\label{L}
 L_X=(XX^\dagger)^{1/2}=\frac{\sqrt{B_\sigma B_\sigma^\dagger+\rho^{-2}I}}{\beta},
 \qquad \Delta=\frac1{\beta\rho}=\frac1{1+\rho}.
\end{equation}
Since $\norm{B_\sigma}\le1$ and $\rho\ge11$, we have $\Delta I\preceq L_X\preceq I$ and $\Delta\le1/12<3/35$. Choose an odd polynomial $f$ satisfying all the conditions of Lemma~\ref{lem:f}. We use it to amplify the singular values of $X$ and define
\[
 F=f^{(\sv)}(X)=f(L_X)L_X^{-1}X .
\]
Then $\ker F=\ker X$. For each singular value $s$ of $X$ in $[\Delta,2\Delta]$, we have $f(s)/s\ge c_1/(2\Delta)=c_1\beta\rho/2$. Implementing $F$ requires $\deg f=O(\rho)$ queries to $U_B$ and no queries to $U_b$.

We now use $Z=FP$ in place of $XP$. This choice still satisfies the conditions of Lemma~\ref{lem:pair}. For any integer $n\ge5$, from now on we define $v,t,w$ by~\eqref{pn} with this new $Z$. Explicitly,
\[
 \col v{tb}=p_n(|FP|)\phi,\qquad
 w=(c_2n s p_n(s))^{(\sv)}(FP)\phi=\frac{c_2 n}{\beta}f(L_X)L_X^{-1}(B_\sigma v-tb/\rho).
\]
Since $B_\sigma x=b/\rho$, multiplying $w$ on the left by $\beta B_\sigma^{-1}L_X f(L_X)^{-1}/(c_2n)$ gives $v-tx$. Hence
\begin{equation}\label{correction}
 t\Pi x=\Pi v-\frac{\beta}{c_2 n}\Pi B_\sigma^{-1}L_X f(L_X)^{-1}w .
\end{equation}
We now bound the size of the correction term. By~\eqref{L} and~\eqref{terminal},
\begin{align}
 \beta^2\Pi B_\sigma^{-1} L_X^2 (B_\sigma^{-1})^\dagger\Pi
 &=\Pi+\frac{\sigma^2}{\rho^2}\Pi B^{-1}(B^{-1})^\dagger\Pi,\nonumber\\
 \norm{\beta\Pi B_\sigma^{-1}L_X f(L_X)^{-1}}
&\le\frac1{c_1}\sqrt{1+\left(\frac{\sigma \kappa_\Pi}{\rho}\right)^2}.\label{pre}
\end{align}
Thus choosing $n=\Theta(1+\sigma \kappa_\Pi/\rho)$ suffices to bound the norm of the correction operator in~\eqref{correction} by a constant.

\parthead{Separating the inverse term}
We still need to implement the operator $\beta\Pi B_\sigma^{-1}L_X f(L_X)^{-1}$ in~\eqref{correction}. Suppose that we replace $\Pi B_\sigma^{-1}$ by $\sigma\Pi B^{-1}$ and encode $B^{-1}$ and $L_X f(L_X)^{-1}$ separately. Multiplying their respective norm bounds gives only $\beta\sigma\kappa/c_1$. Compared with~\eqref{pre}, this loses the factor of $\rho$ that we saved. Can we isolate the part that requires inversion?

Let $B_\sigma=U\Sigma V^\dagger$. Substituting this decomposition into~\eqref{L} gives
\begin{equation}\label{sy}
 L_X=Us(\Sigma)U^\dagger,\qquad
 s(y)=\frac{\sqrt{y^2+\rho^{-2}}}{\beta}
     =\sqrt{\Delta^2+\frac{y^2}{\beta^2}} .
\end{equation}
For each singular value $y>0$ of $B_\sigma$, the corresponding singular value of $\beta B_\sigma^{-1}L_X f(L_X)^{-1}$ is $\beta y^{-1} s(y) f(s(y))^{-1}$.
We add and subtract the value of $s(y)/f(s(y))$ at $y=0$. Since $s(0)=\Delta$, we can write the corresponding singular value as
\[
 \frac{\beta}{y}\frac{s(y)}{f(s(y))}
 =\frac{\beta}{y}\left(\frac{s(y)}{f(s(y))}-\frac{\Delta}{f(\Delta)}\right)
 +\frac{\beta\Delta}{f(\Delta)}\,\frac1y .
\]
Since $s(y)-\Delta=y^2/[\beta^2(s(y)+\Delta)]$, the difference in parentheses in the first term has a zero of order at least two at $y=0$. Thus the first term has no singularity at $y=0$. Only the second term requires inversion, and the coefficient of $1/y$ is $1/(\rho f(\Delta))=O(1/\rho)$.

If we approximate the two quotients in parentheses by two different polynomials, their difference need not vanish at $y=0$, even when both errors are small. We therefore use a single even polynomial $g$ to approximate $s/f(s)$ and evaluate it at $s=s(y)$ and $s=\Delta$.

\Needspace{11\baselineskip}
How do we construct $g$? By Lemma~\ref{lem:f}, for $\Delta\le s\le1$ we have $c_1\le f(s)\le1$. We can therefore take the polynomial $h_{1/c_1}$ from Lemma~\ref{lem:h} and use $(2/c_1)h_{1/c_1}(f(s))$ to approximate $1/f(s)$. Let
\begin{equation}\label{g}
 g(s)=\frac{2s}{c_1}h_{1/c_1}(f(s)).
\end{equation}
Replacing the two quotients in parentheses by $g(s(y))$ and $g(\Delta)$, respectively, we denote the resulting first term by
\begin{equation}\label{Q}
 Q(y)=\frac{\beta}{y}\big[g(s(y))-g(\Delta)\big]\quad(y\ne0),\qquad Q(0)=0 .
\end{equation}
By~\eqref{sy}, whenever $g$ is an even polynomial, $g(s(y))-g(\Delta)$ contains a factor of $y^2$, so we can cancel the $y$ in the denominator. To implement $Q/2$ by QSVT, we must also show that $|Q(y)|\le2$ on all of $[-1,1]$. The following lemma gives this bound. Its proof is in Appendix~\ref{app:poly}.

\begin{lemma}\label{lem:Q}
Let $\rho>0$, $\beta=1+\rho^{-1}$, $\Delta=1/(\beta\rho)\le3/35$, and $0<\xi\le e^{-9}$. Choose $f$ satisfying all the conditions of Lemma~\ref{lem:f}, and take $h_{1/c_1}$ with accuracy $\xi$ as in~\eqref{hfixed} of Lemma~\ref{lem:h}. Define $s(y),g,Q$ by~\eqref{sy}, \eqref{g}, and~\eqref{Q}, respectively. Then $g$ is a real even polynomial satisfying
\begin{equation}\label{gerr}
 \left|\frac{f(s)g(s)}s-1\right|\le\xi\qquad(\Delta\le s\le1).
\end{equation}
Moreover, $Q$ is a real odd polynomial satisfying
\[
 \deg Q=(\deg f)(\deg h_{1/c_1}),\qquad |Q(y)|\le2\quad(-1\le y\le1).
\]
\end{lemma}

Equation~\eqref{gerr} shows that on $[\Delta,1]$, $g(s)$ approximates $s/f(s)$ with relative error at most $\xi$. Since all eigenvalues of $L_X$ lie in this interval, we can use $g(L_X)$ to approximate $L_X f(L_X)^{-1}$. For each singular value $y>0$ of $B_\sigma$, \eqref{Q} gives
\[
 \frac{\beta g(s(y))}{y}=Q(y)+\frac{\beta g(\Delta)}{y}.
\]
Returning to matrix form via~\eqref{sv} and then using~\eqref{terminal}, we obtain
\begin{align}
 \beta B_\sigma^{-1}g(L_X)
 &=\beta V\Sigma^{-1}g(s(\Sigma))U^\dagger\notag\\
 &=V\big[Q(\Sigma)+\beta g(\Delta)\Sigma^{-1}\big]U^\dagger\notag\\
 &=Q^{(\sv)}(B_\sigma^\dagger)+\beta g(\Delta)B_\sigma^{-1},\nonumber\\
 \Pi\beta B_\sigma^{-1}g(L_X)
 &=\Pi Q^{(\sv)}(B_\sigma^\dagger)+\sigma\beta g(\Delta)\Pi B^{-1}.
 \label{split}
\end{align}
For the first term, Lemma~\ref{lem:Q} allows us to apply the singular value transformation for $Q/2$ to $B_\sigma^\dagger$ and include the factor of $2$ in the weight of this term in the linear combination. For the second term, setting $s=\Delta$ in~\eqref{gerr} gives $0<\beta g(\Delta)\le(1+\xi)/(c_1\rho)$. Hence the coefficient of $\Pi B^{-1}$ is $O(\sigma/\rho)$.

\parthead{Choosing the two amplification factors}
If we implement $B^{-1}/(2\kappa)$ in the second term as in the previous subsection, its weight will be of order $\sigma\kappa/\rho$. We want to replace $\kappa$ here by $\kappa_\Pi$. To do this, we also amplify the target component by a factor of $\gamma=4\kappa/(3\kappa_\Pi)$ when taking the inverse. By~\eqref{terminal}, for $\gamma\ge1$ we have $\gamma\Pi B^{-1}=\Pi B_\gamma^{-1}$, so
\begin{equation}\label{split-gamma}
 \Pi\beta B_\sigma^{-1}g(L_X)
 =\Pi Q^{(\sv)}(B_\sigma^\dagger)
 +\frac{2\sigma\Gamma}{\gamma}\beta g(\Delta)\,\Pi\frac{B_\gamma^{-1}}{2\Gamma}.
\end{equation}
Taking $\gamma=\dfrac{4\kappa}{3\kappa_\Pi}$ gives
\begin{equation}\label{gamma} \norm{B_\gamma^{-1}}\leq \sqrt{\|\Pi B_\gamma^{-1}\|^2+\|(I-\Pi)B_\gamma^{-1}\|^2}\le\sqrt{\gamma^2\kappa_\Pi^2+\kappa^2}\le\Gamma,\qquad
 \Gamma=\tfrac53\kappa .
\end{equation}
Since $\Gamma/\gamma=5\kappa_\Pi/4$, the coefficient of the second term is $O(\sigma \kappa_\Pi/\rho)$, in agreement with~\eqref{pre}.

\parthead{Final output}
Starting from~\eqref{correction}, we first use $g(L_X)$ to approximate $L_X f(L_X)^{-1}$ and then apply~\eqref{split-gamma} to separate the inverse term. Finally, we approximate $B_\gamma^{-1}/(2\Gamma)$ by applying the singular value transformation for $h_\Gamma$ to $B_\gamma^\dagger$. These steps give
\begin{align} \label{wholeprocess}
t\Pi x &=\Pi v-\frac{\beta}{c_2 n}\Pi B_\sigma^{-1}L_X f(L_X)^{-1}w\notag\\
&\approx \Pi v-\frac{\beta}{c_2 n}\Pi B_\sigma^{-1}g(L_X) w\notag\\
&=\frac{1}{2}\Pi (2v)-\frac{1}{c_2 n}\left(  \Pi Q^{(\sv)}(B_\sigma^\dagger)
+\frac{2\sigma\Gamma}{\gamma}\beta g(\Delta)\,\Pi\frac{B_\gamma^{-1}}{2\Gamma}\right)w\notag\\
&\approx \frac{1}{2}\Pi (2v)-\frac{2}{c_2 n} \Pi (Q/2)^{(\sv)}(B_\sigma^\dagger)w
-\frac{2\sigma\Gamma\beta g(\Delta)}{\gamma c_2 n}\,\Pi h_\Gamma^{(\sv)}(B_\gamma^{\dagger})w.
\end{align}
Let
\[
 \lambda_\sigma=\frac{2\sigma\Gamma\beta g(\Delta)}{\gamma c_2 n}.
\]
We use LCU (Lemma~\ref{lem:be-lcu}) to form the following linear combination.
\begin{center}
\renewcommand{\arraystretch}{1.42}
\begin{tabular}{@{}clcc@{}}
\toprule
Branch & Initial vector & Transformation applied to the vector & Weight\\
\midrule
$1$ & $2v$ & $I$ & $1/2$\\
$2$ & $w$ & $-(Q/2)^{(\sv)}(B_\sigma^\dagger)$ & $2/(c_2n)$\\
$3$ & $w$ & $-h_\Gamma^{(\sv)}(B_\gamma^\dagger)$ & $\lambda_\sigma$\\
\bottomrule
\end{tabular}
\end{center}
The last two branches both start from $w$.
This gives
\begin{equation}\label{output}
\zeta_\sigma=\frac1\Lambda\left[
\tfrac12\Pi(2v)-\frac2{c_2n}\Pi(Q/2)^{(\sv)}(B_\sigma^\dagger)w
-\lambda_\sigma\Pi h_\Gamma^{(\sv)}(B_\gamma^\dagger)w
\right],
\end{equation}
where $\Lambda\geq 1/2+2/(c_2n)+\lambda_\sigma$. If the sum of the three weights is smaller than $\Lambda$, we assign the remaining weight to a fourth branch with zero output. This requires no additional label qubits or oracle queries.

By~\eqref{fixed} and~\eqref{gamma}, $\lambda_\sigma\le\frac{5(1+\xi)}{3c_1c_2n}\frac{\kappa_\Pi}{r_\Pi}$. To keep the sum of the weights of the two correction terms at most $2/3$, take
\begin{equation}\label{nchoice}
 n=\left\lceil\frac98\left(2+\frac{5(1+\xi)}{3c_1}\max\left\{2,\frac{\kappa_\Pi}{r_\Pi}\right\}\right)\right\rceil,\qquad
 \Lambda=\frac12+\frac23=\frac76.
\end{equation}
Here $9/8=1/(c_2\cdot 2/3)$, and we simply round up to obtain $n$. Since $\max\{2,\kappa_\Pi/r_\Pi\}\ge2$, we have $n\ge5$. If we take a larger $n$, the sum of the weights still does not exceed $\Lambda$.

Thus preparing the approximate solution $v$ and the residual $w$ takes $O(n)=O(\kappa_\Pi/r_\Pi)$ initial state queries, and the correction requires no further queries to $U_b$. This improves the initial state query bound in~\eqref{simplecost} of Section~\ref{sec:simple}.

\subsection{Complexity analysis}\label{sec:analysis}
\begin{theorem}[Quantum algorithm for projected linear systems]\label{thm:proj}
Under the assumptions of Section~\ref{sec:problem}, there is a quantum algorithm that prepares, with probability at least $2/3$, a pure state $|\psi\rangle\in\ran\Pi$ satisfying~\eqref{goal}. The numbers of queries to $U_B$ and $U_b$ are, respectively,
\begin{equation}\label{maincost}
 Q_B=O\!\left(\kappa_\Pi\frac{r}{r_\Pi}+\kappa\log\frac1\eps\right),\qquad
 Q_b=O\!\left(\frac{\kappa_\Pi}{r_\Pi}\right),
\end{equation}
where $\kappa,\kappa_\Pi,r,r_\Pi $ are defined as in \eqref{promises}. Let $L_B=\kappa_\Pi r/r_\Pi+\kappa\log(1/\eps)$. The number of additional elementary gates and the total number of qubits are, respectively,
\begin{equation}\label{mainres}
 O\!\left((1+a_B+g_\Pi)L_B+\frac{\kappa_\Pi}{r_\Pi}\log d_B\right),\qquad
 \lceil\log_2d_B\rceil+a_B+O(1).
\end{equation}
More explicitly, let $E_B=\max\{9,\ln(2/\eps)\}$ and set
\[
 N_B=16.5+25.32\max\{2,\kappa_\Pi/r_\Pi\},\qquad
 D_B=\max\left\{11,\frac{35}{24}r+\frac{23}8\right\}.
\]
Then the two query counts satisfy
\begin{equation}\label{queries}
 Q_B\le N_BD_B+\max\{14D_B,10\kappa\}E_B+3,\qquad Q_b\le N_B .
\end{equation}
\end{theorem}

\begin{remark}
If the bounds $\kappa,\kappa_\Pi,r$ are sufficiently tight, then
    \[ Q_B=O\!\left(\frac{\norm{B^{-1}b}\norm{\Pi B^{-1}}}{\norm{\Pi B^{-1}b}}+\norm{B^{-1}}\log\frac1\eps\right),\qquad
Q_b=O(\norm{\Pi B^{-1}}/\norm{\Pi B^{-1}b}).\]
If $\Pi=I$, so that there is no projection step, then \[ Q_B=O\!\left(\norm{B^{-1}}\log\frac1\eps\right),\qquad
Q_b=O(\norm{ B^{-1}}/\norm{ B^{-1}b}).\]
This matches the query complexity in~\cite[Theorem~5.7]{gjl}, which is optimal up to constant factors by Theorem~6.1 of the same paper.
\end{remark}

\begin{proof}
\parthead{(1) Choice of parameters}
We briefly explain why we chose the parameters in the algorithm.

Consider first $\rho,\sigma$. Increasing $\rho$ lowers the upper bound on $\norm{(I-\Pi)x}$, but since $\deg f=O(\rho)$, it also raises the cost of implementing $F$.
To ensure the desired output accuracy and success probability, it suffices to require
\begin{equation}\label{param-cond}
 \rho\ge11,\qquad r/\rho\le3/5,\qquad \sigma/\rho=2/(3r_\Pi).
\end{equation}
This gives~\eqref{fixed}.
Then $\Delta\le1/12<3/35$, and both estimates in~\eqref{xy} hold. Also, $\gamma=4\kappa/(3\kappa_\Pi)\ge4/3$, so~\eqref{gamma} gives $\norm{B_\gamma^{-1}}\le\Gamma=5\kappa/3$.

We next consider $n$. Why do we take the maximum of $\kappa_\Pi/r_\Pi$ and $2$ in~\eqref{nchoice}? In addition to the weights of the two correction terms, we need to control the norm of the correction term in~\eqref{correction}. In this paragraph, let $M=\max\{2,\kappa_\Pi/r_\Pi\}$. By~\eqref{nchoice},
\[
 c_1c_2n\ge3c_1+\frac52(1+\xi)M\ge\frac43+\frac52M .
\]
Hence
\[
 \frac2{c_2n}+\lambda_\sigma
 \le\frac{1}{c_1c_2n}\left(2c_1+\frac53(1+\xi)M\right)\le\frac23 .
\]
Moreover, $M\ge2$ ensures that $\sqrt{1+4M^2/9}\le(2M+1)/3$. By $\sigma/\rho=2/(3r_\Pi)$ and~\eqref{pre},
\begin{equation}\label{corr-bound}
 \frac{\beta}{c_2n}\norm{\Pi B_\sigma^{-1}L_X f(L_X)^{-1}}
 \le\frac{\sqrt{1+4\kappa_\Pi^2/(9r_\Pi^2)}}{c_1c_2n}
 \le\frac{(2M+1)/3}{4/3+5M/2}\le\frac4{15}.
\end{equation}
Together with $\norm w\le1$, this shows that the correction term in~\eqref{correction} has norm at most $4/15$.

\parthead{(2) Output accuracy and success probability}
What errors do the two approximations in~\eqref{wholeprocess} introduce? By~\eqref{gerr},
$\norm{L_X^{-1}f(L_X)g(L_X)-I}\le\xi$. Together with~\eqref{pre} and~\eqref{corr-bound}, this gives the following bound on the error of the first approximation.
\[
 \frac{\beta}{c_2 n}\norm{\Pi B_\sigma^{-1}\big(g(L_X)-L_X f(L_X)^{-1}\big)w}
 \le\frac{\xi\sqrt{1+4\kappa_\Pi^2/(9r_\Pi^2)}}{c_1c_2n}\le\frac4{15}\xi .
\]
By~\eqref{hfixed}, every singular value $s$ of $B_\gamma$ satisfies $|2\Gamma h_\Gamma(s)-1/s|\le\xi/s$, so
\[
 \norm{h_\Gamma^{(\sv)}(B_\gamma^\dagger)-B_\gamma^{-1}/(2\Gamma)}
 \le\frac{\xi}{2\Gamma}\norm{B_\gamma^{-1}}\le\frac\xi2 .
\]
Adding the two errors gives
\begin{equation}\label{err}
 \norm{\Lambda\zeta_\sigma-t\Pi x}
 \le\left(\frac4{15}+\frac{\lambda_\sigma}2\right)\xi\le\frac23\xi=:\delta .
\end{equation}

To choose the number of rounds of amplitude amplification, we need both lower and upper bounds on $t\norm{\Pi x}$. By~\eqref{tbound} and~\eqref{xy},
\[
 t\norm{\Pi x}\ge\frac{\norm{\Pi x}}{1+9/25+\norm{\Pi x}^2}
 \ge\min_{2/3\le y\le2}\frac{y}{1+9/25+y^2}=\frac{75}{203}.
\]
Since $\norm{2p_n(|FP|)-I}\le1$, applying this operator to $\phi$ and taking the first block gives $\norm{2v}\le1$. Thus, by~\eqref{correction} and~\eqref{corr-bound},
\[
 t\norm{\Pi x}\le\norm{\Pi v}+\frac4{15}\le\frac12+\frac4{15}=\frac{23}{30}.
\]
Since $\Lambda=7/6$ and $\delta\le2e^{-9}/3$, we have
\[
 0.316<\frac{75/203-\delta}{\Lambda}\le\norm{\zeta_\sigma}
 \le\frac{23/30+\delta}{\Lambda}<0.658 .
\]

One round of amplitude amplification changes the success amplitude to $\sin(3\arcsin\norm{\zeta_\sigma})$~\cite[Eq.~(8)]{aa}. Hence
\[
 \Pr\{\text{success}\}=\sin^2(3\arcsin\norm{\zeta_\sigma})
 \ge\min_{s\in\{0.316,0.658\}}(3s-4s^3)^2>2/3 .
\]
On success, the resulting pure state is still $|\psi\rangle=\zeta_\sigma/\norm{\zeta_\sigma}\in\ran\Pi$.

For any two nonzero vectors $a,b$, write $\widehat a=a/\norm a$ and $\widehat b=b/\norm b$. Expanding the squared Euclidean norm gives
\[
 \norm{\widehat a-\widehat b}^2
 =\frac{\norm{a-b}^2-(\norm a-\norm b)^2}{\norm a\norm b}
 \le\frac{\norm{a-b}^2}{\min\{\norm a,\norm b\}^2}.
\]
Since $t\Pi x=(t\sigma/\rho)\Pi B^{-1}b$ and $t>0$, applying this inequality to $\Lambda\zeta_\sigma$ and $t\Pi x$ and using~\eqref{err} gives
\[
 \left\||\psi\rangle-\frac{\Pi B^{-1}b}{\norm{\Pi B^{-1}b}}\right\|
 \le\frac{\delta}{75/203-\delta}
 \le\frac{\eps/3}{75/203-2e^{-9}/3}<\eps .
\]

\parthead{(3) Matrix queries, initial state queries, and additional elementary gates}
To implement $F$, we first construct a block-encoding of $D_\sigma$. By~\eqref{columns},
\[
 D_\sigma=\frac{1+\sigma^{-1}}2 I+
           \frac{1-\sigma^{-1}}2 (I-2\Pi).
\]
If $\sigma=1$, then $D_\sigma=I$. If $\sigma>1$, both coefficients are positive and sum to $1$. By Lemma~\ref{lem:be-lcu}, LCU gives a $(1,1,0)$-block-encoding of $D_\sigma$.
By Lemma~\ref{lem:be-prod}, implementing the block-encoding of $D_\sigma$ and then calling $U_B$ gives a $(1,a_B+1,0)$-block-encoding of $B_\sigma=BD_\sigma$.
The two calls share at most one ancilla qubit, so the all-zero check takes at most one CNOT gate. The total cost is one call to $U_B$ and $O(1+g_\Pi)$ additional elementary gates.
Next consider the implementation of $X$. By~\eqref{X},
\[
 X=
 \begin{pmatrix}\frac1\beta I&-\frac{1}{\beta\rho}I\end{pmatrix}
 \begin{pmatrix}
 B_\sigma&0\\
 0&I
 \end{pmatrix}.
\]
A block-encoding of $X$ requires only one controlled call to $U_B$ and $O(1+g_\Pi)$ additional elementary gates.
Since $f$ is an odd polynomial, the QSVT construction in Section~\ref{sec:be} implements $F=f^{(\sv)}(X)$ between the same input and output subspaces with a total of $\deg f$ queries to $U_X$ and its adjoint.
This amounts to $\deg f$ controlled calls to $U_B$ and $O(\deg f(1+g_\Pi+a_B))$ additional elementary gates.

We now apply a singular value transformation to $Z=FP$.
Let $U_F$ be a block-encoding of $F$ satisfying
\( (\langle0_{\rm out}|\otimes I)U_F
 (|0_{\rm in}\rangle\otimes I)=F.\)
Since
\( (\langle0_{\rm out}|\otimes I)U_F
 (|0_{\rm in}\rangle\otimes P)=FP,\)
and $\phi\in\ran P$, it suffices to choose the following operators in the QSVT construction of Section~\ref{sec:be}.
\[
 \mathcal U=U_F,\qquad
 P_{\rm in}=|0_{\rm in}\rangle\langle0_{\rm in}|\otimes P,
 \qquad
 P_{\rm out}=|0_{\rm out}\rangle\langle0_{\rm out}|\otimes I.
\]
This avoids constructing a separate block-encoding of $P$.
How many initial state queries do we need for the phase rotations associated with these two projections?
For $P_{\rm out}$, we need no initial state queries.
For $P_{\rm in}$, we have
\[
 (I\otimes U_b^\dagger)P_{\rm in}(I\otimes U_b)
 =|0_{\rm in}\rangle\langle0_{\rm in}|\otimes
 \begin{pmatrix}
 I&0\\
 0&|0\rangle\langle0|
 \end{pmatrix},
\]
so each rotation takes two initial state queries.
For the controlled version, we control only the middle rotation. We do not need controlled access to $U_b$.
We apply the singular value transformations for $2p_n(s)-1$ and $c_2nsp_n(s)$ to $FP$. These polynomials have degrees $2n-2$ and $2n-1$, respectively.
The QSVT circuit structure~\cite[Definition~15, Corollary~18, and Lemma~19]{qsvt} lets us implement both polynomials at once. The first $2n-2$ steps form $n-1$ pairs
\[
e^{\ii\theta_{2j}(2P_{\rm in}-I)}
U_F^\dagger
e^{\ii\theta_{2j-1}(2P_{\rm out}-I)}
U_F,\qquad j=1,\ldots,n-1.
\]
The odd polynomial requires one additional step at the end,
\[
e^{\ii\theta_{2n-1}(2P_{\rm out}-I)}U_F .
\]
The phase angles are chosen separately for the two polynomials and applied conditionally on the branch label. Thus the two branches can share the first $2n-2$ queries to $U_F$ and its adjoint. Only the odd polynomial branch performs the last step.
Each pair has one phase rotation for $P_{\rm in}$, for a total of $2(n-1)$ initial state queries.
Counting one more initial state query to prepare $\phi$ and using the cost of $F$ above, we obtain the following counts for matrix queries, initial state queries, and additional elementary gates, respectively, in preparing $2v,w$.
\[
(2n-1)\deg f,\qquad 1+2(n-1)=2n-1,\qquad O(n\deg f (1+g_\Pi+a_B)+n\log d_B).
\]
In the even branch, the component with column label $|0\rangle$ gives $2v$. This block is in $\ran P$, so no further check with $U_b$ is needed. In the odd branch, the component in the output subspace gives $w$, again without querying $U_b$.

We next implement $Q/2$ and $h_\Gamma$ in the correction step.
By Section~\ref{sec:be}, we can use QSVT to apply the odd polynomials $Q/2$ and $h_\Gamma$ to the singular values of $B_\sigma^\dagger$ and $B_\gamma^\dagger$, respectively. The two transformations require $\deg Q$ and $\deg h_\Gamma$ matrix queries, respectively, and no initial state queries.
By Lemmas~\ref{lem:h} and~\ref{lem:Q} and the identity $\ln(1/\xi)=E_B$, we have
\[
 d_{\rm c}:=\max\{\deg Q,\deg h_\Gamma\}
 <\max\left\{(\deg f)\left(\frac92 E_B+1\right),
 2\Gamma E_B+1\right\}.
\]
Here we use $h_{1/c_1}$ only to compute the coefficients of $Q$ classically.
Can these two singular value transformations also share matrix queries as in the preceding paragraph?
Since both polynomials are odd, their degrees differ by an even integer. We can therefore pad the branch of lower degree with pairs of the signal unitary and its adjoint, setting the corresponding phases to zero, so that both branches use $d_{\rm c}$ queries.
The block-encodings of $B_\sigma$ and $B_\gamma$ differ only in the rotation angles used to construct $D_\sigma,D_\gamma$. Thus, by choosing the corresponding rotation angles and QSVT phases according to the label, the two branches can share queries to $U_B$ and its adjoint.
We now count the additional elementary gates. Each of $D_\sigma$ and $D_\gamma$ can be block-encoded with a constant number of single-qubit gates and one controlled reflection $I-2\Pi$. Thus each matrix query costs $O(1+g_\Pi)$ additional elementary gates. The block-encodings of $B_\sigma,B_\gamma$ each use $a_B+1$ ancilla qubits. Each QSVT phase rotation therefore uses an all-zero check on these $a_B+1$ qubits, which takes $O(1+a_B)$ elementary gates. Since the linear combination has only three branches, choosing rotation angles and phases according to the label increases the gate count by at most a constant factor. The two correction matrices thus require the following numbers of matrix queries, initial state queries, and additional elementary gates, respectively.
\[
 d_{\rm c},\qquad 0,\qquad O\!\left(d_{\rm c}(1+a_B+g_\Pi)\right).
\]
We now apply the two correction matrices to $w$ in their respective branches.
By the method of Lemma~\ref{lem:be-prod}, both correction branches can reuse the ancilla qubits used to prepare $w$.
Before the correction, we use a flag qubit to record whether the reused ancilla qubits are all zero. This takes only $O(1+a_B)$ elementary gates.
Taking the component in which the flag and all remaining ancilla qubits are zero gives, respectively,
\[
 -(Q/2)^{(\sv)}(B_\sigma^\dagger)w,\qquad
 -h_\Gamma^{(\sv)}(B_\gamma^\dagger)w .
\]

We include the preparation and uncomputation of the label state, the marking of the target component, and one round of amplitude amplification. This uses the preparation circuit twice and its adjoint once, for three calls in all. The numbers of matrix queries and initial state queries then satisfy
\[
 Q_B\le3\big((2n-1)\deg f+d_{\rm c}\big),
 \qquad Q_b\le3(2n-1).
\]
The number of additional elementary gates is
\[
 O\!\left(
 \big(n\deg f+d_{\rm c}\big)(1+a_B+g_\Pi)
 +n\log d_B
 \right).
\]
We now bound these three costs separately. By~\eqref{nchoice} and $c_1=4/9$,
\[
 n<1+\frac94+\frac{135}{32}(1+\xi)
 \max\{2,\kappa_\Pi/r_\Pi\}.
\]
Since $135(1+e^{-9})/32<4.22$, we have $3(2n-1)\le N_B$.
By Lemma~\ref{lem:f}, $\deg f=\odd{7(1+\rho)/8}$.
If $\rho=11$, then $\deg f=11$.
If $\rho=5r/3>11$, then
\[
 \deg f<\frac{7(1+\rho)}8+2
 =\frac{35}{24}r+\frac{23}8.
\]
Thus $\deg f\le D_B$.
Finally, since $E_B\ge9$ and $\Gamma=5\kappa/3$, we have
\[
 3d_{\rm c}\le\max\{14D_B,10\kappa\}E_B+3.
\]
Combining these estimates gives~\eqref{queries}.
Since $\kappa_\Pi/r_\Pi\ge1$ and $1\le r\le\kappa$, we have $N_B=O(\kappa_\Pi/r_\Pi)$ and $D_B=O(r)$. This proves~\eqref{maincost} and the elementary gate bound in~\eqref{mainres}.

\parthead{(4) Number of qubits}
The data register uses $\lceil\log_2d_B\rceil$ qubits.
In the construction above, the block-encoding of $B_\sigma$ uses $a_B+1$ ancilla qubits, and implementing $X$ requires two additional label qubits.
Applying QSVT to $X$ to obtain $F$ and to $FP$ to prepare $2v,w$ takes one additional ancilla qubit per transformation. Thus preparing $2v,w$ takes $a_B+5$ ancilla qubits in total.

Since the block-encodings of $B_\sigma^\dagger,B_\gamma^\dagger$ each use $a_B+1$ ancilla qubits, the QSVT circuits for the two correction matrices each use $a_B+2$ ancilla qubits.
Of the $a_B+5$ qubits used to prepare $w$, we reuse $a_B+2$, so we need only one additional flag qubit.

Finally, the three-term linear combination requires two label qubits.
By~\cite[Corollary~7.12]{barenco}, the all-zero checks, the phase rotations associated with projections, and the multi-controlled gates in amplitude amplification require only one reusable ancilla qubit, which can also be used to implement the reflection $I-2\Pi$.
We precompute all phases classically, so no quantum register is needed to store the polynomial degrees.
Thus the total number of qubits is
\[
 \lceil\log_2d_B\rceil+\max\{a_B+5,a_B+2\}+1+2+O(1)
 =\lceil\log_2d_B\rceil+a_B+O(1).
\]
In particular, if implementing $I-2\Pi$ requires at most one ancilla qubit, the total number of qubits is at most $\lceil\log_2d_B\rceil+a_B+9$.
\end{proof}

\section{Time-independent linear ordinary differential equations}\label{sec:const}

\subsection{Problem statement and approximation of short-time evolution}\label{sec:problem1}
\parthead{Problem statement}
Consider the homogeneous linear ordinary differential equation
\begin{equation}\label{ode}
 u'(t)=-Au(t),\qquad u(0)=u_0,\qquad A\in\mathbb C^{N\times N},\quad \norm{u_0}=1 .
\end{equation}
Let $T>0$ and $0<\eps\le1/4$. Denote the solution at time $t$ by $u(t)=e^{-tA}u_0$. Our goal is to prepare, with probability at least $2/3$, a pure state $|\psi\rangle$ satisfying $\norm{|\psi\rangle-u(T)/\norm{u(T)}}\le\eps$.

\parthead{Query model and assumptions}
We are given $\alpha>0$, an exact block-encoding $U_A$ of the matrix $A$, and a unitary $U_0$ for preparing the initial state, with
\[
 U_A\in(\alpha,a,0)\BE(A),\qquad U_0|0\rangle=|u_0\rangle .
\]
Let $Q_A,Q_0$ denote the numbers of queries to $U_A,U_0$, respectively. A call to either adjoint counts as one query, as does a call to controlled $U_A$ or its adjoint. We do not need controlled access to $U_0$. Suppose we know upper bounds $M,M_u$ on the norms of the matrix exponential and the solution vector, respectively, over $[0,T]$, and a constant-factor estimate $r_T$ of the final norm $\norm{u(T)}$. These satisfy
\begin{equation}\label{inputs}
 \max_{0\le t\le T}\norm{e^{-tA}}\le M,\qquad
 \max_{0\le t\le T}\norm{u(t)}\le M_u\le M,\qquad 0<r_T\le \norm{u(T)}\le2r_T .
\end{equation}
Let $R=M_u/r_T$. The initial condition at $t=0$ gives $1\le M_u\le M$, and we have $1\le M_u/\norm{u(T)}\le R\le2M_u/\norm{u(T)}$.

\parthead{Approximation of short-time evolution}
Divide $[0,T]$ into $\tau=\max\{7,\lceil2\alpha T\rceil\}$ equal segments. Write $\widetilde A=A/\alpha$ and $h=\alpha T/\tau\le1/2$. Choose a truncation order $d\ge1$ and approximate $e^{-TA/\tau}$ by a Taylor polynomial $S$. The polynomial and the bound $\eta$ on the relative error in one step satisfy
\begin{equation}\label{trunc}
 S=\sum_{k=0}^d\frac{(-h\widetilde A)^k}{k!},\qquad
 \eta=\frac{\sqrt e}{2^{d+1}(d+1)!}\le\frac1\tau\ln\!\left(1+\min\left\{\frac{\eps}{4},0.003\right\}\right).
\end{equation}
Here $\eps/4$ controls the error after normalization, and $0.003$ ensures that $\norm{S^j}\le1.003M$. To represent the Taylor order in a binary register, we choose the smallest integer $d\ge1$ satisfying~\eqref{trunc} for which $d+1$ is a power of two.

In the following lemma, we compute the discretization error and number of Taylor terms. The proofs of the lemmas in this section are given in Appendix~\ref{app:mat}.
\begin{lemma}\label{lem:disc}\leavevmode
\par\noindent\textup{(1)} For every $0\le j\le \tau$,
\begin{equation}\label{disc}
 \norm{S^j}\le1.003M,\qquad
 \norm{(S^j-e^{-jTA/\tau})u_0}\le\min\{\eps/4,0.003\}\norm{u(jT/\tau)}.
\end{equation}
\noindent\textup{(2)} Under the above truncation rule, the number of Taylor terms satisfies
\[
 d+1<\frac{4L}{\ln L}
 =O\!\left(\frac{\ln(\tau/\eps)}{\ln\ln(\tau/\eps)}\right),\qquad
 L=\ln\!\left(\frac{\sqrt e\,\tau}{\ln(1+\min\{\eps/4,0.003\})}\right).
\]
\end{lemma}

Taking $j=\tau$ gives $\norm{S^\tau u_0-u(T)}\le \min\{\eps/4,0.003\} \norm{u(T)}$. It remains to prepare a quantum state proportional to $S^\tau u_0$. 

\subsection{Reduction to a projected linear system}\label{sec:taylor-system}
\parthead{\phantomsection\label{tech:taylor}Constructing the linear system}
First consider the recurrence
\begin{equation}\label{basic}
 x_0=\frac25\sqrt{\tau}\,u_0,\qquad x_{j+1}=Sx_j\quad(0\le j<\tau).
\end{equation}
Then $x_j=\frac25\sqrt{\tau}\,S^ju_0$.

This recurrence uses $S$. To construct a linear system directly from $\widetilde A$, we write a separate recurrence for each Taylor term of $S$. Set $y_{0,0}=x_0$. For $j=0,\ldots,\tau-1$, successively set
\[
 y_{j,k}=-\frac{2h}{k}\widetilde A y_{j,k-1}\quad(1\le k\le d),\qquad
 y_{j+1,0}=\sum_{k=0}^{d}2^{-k}y_{j,k}.
\]
The recurrence gives $y_{j,k}=(-2h\widetilde A)^k y_{j,0}/k!$, so $y_{j+1,0}=S y_{j,0}$. Comparing with~\eqref{basic} gives $y_{j,0}=x_j$. We scale the term of order $k$ by $2^k$ and multiply it by $2^{-k}$ when taking the sum. Thus the sum of the squared coefficients is at most $4/3$, independently of $d$.

Order the variables first by time and then by Taylor order, retaining only $y_{\tau,0}$ at the final time. Write
\[
 Y=\big(y_{0,0}^{\top},\ldots,y_{0,d}^{\top},\;\ldots,\;
          y_{\tau-1,0}^{\top},\ldots,y_{\tau-1,d}^{\top},\;y_{\tau,0}^{\top}\big)^{\top},
 \qquad b=(u_0^{\top},0,\ldots,0)^{\top}.
\]
Set $c_3=8/3$. For $1\le k\le d$, let $s_k=2^{\lceil\log_2 k\rceil}$ be the smallest power of two greater than or equal to $k$. Multiply the recurrence of order $k$ by $k/s_k$ and denote the normalized coefficient matrix by $B$. This gives the linear system
\begin{equation}\label{system}
 c_3 B Y=b .
\end{equation}
We define $B$ by specifying the blocks on the left-hand side of~\eqref{system}. For any $Y$ partitioned as above, $B$ satisfies
\[
 \begin{alignedat}{2}
 (c_3 B Y)_{0,0}   &=5y_{0,0}/(2\sqrt{\tau}),\\
 (c_3 B Y)_{j,k}   &=\tfrac{k}{s_k}\,y_{j,k}+\tfrac{2h}{s_k}\widetilde A y_{j,k-1},
       &\qquad &0\le j<\tau,\quad 1\le k\le d,\\
 (c_3 B Y)_{j+1,0} &=y_{j+1,0}-\sum_{k=0}^{d}2^{-k}y_{j,k},
       &&0\le j<\tau.
 \end{alignedat}
\]
We require $\tau\ge7$ so that the coefficient $5/(2\sqrt{\tau})$ in the first row is at most $1$.

\parthead{Choosing the projection}
Let $\Pi=|\tau,0\rangle\langle\tau,0|\otimes I_N$. Since $B^{-1}b=c_3Y$, we have
\begin{equation}\label{end-taylor}
 \Pi B^{-1}b=c_3|\tau,0\rangle\otimes y_{\tau,0}
 =\frac{2c_3}{5}\sqrt{\tau}\,|\tau,0\rangle\otimes S^\tau u_0 .
\end{equation}
To obtain the desired quantum state, we prepare the projected solution state and discard the index register, whose value is fixed at $(\tau,0)$. We now give the norm bound and block-encoding for $B$ in Lemma \ref{lem:block}, and bound the four quantities of~\eqref{promises} in Lemma \ref{lem:inv}.

\begin{lemma}\label{lem:block}
Let $b_c=\lceil\log_2(\tau+1)\rceil+\log_2(d+1)=O(\log\tau+\log\log(\tau/\eps))$. Then $\norm B\le1$, and we can implement $U_B\in(1,a_B,0)\BE(B)$ with one call to controlled $U_A$ and $O(b_c)$ additional elementary gates, where
\[
 a_B=\max\{a,\log_2(d+1)\}+O(1).
\]
\end{lemma}
\begin{lemma}\label{lem:inv}
The matrix $B$ is invertible. Set $k_\tau=5.5$ for $7\le\tau<20$ and $4.5$ for $\tau\ge20$. Then
\begin{equation}\label{kone}
 \begin{aligned}
 \norm{B^{-1}}&\le\kappa=k_\tau\tau M,&
 \norm{\Pi B^{-1}}&\le \kappa_\Pi=3.60\sqrt\tau\,M,\\
 \norm{B^{-1}b}&\le r=0.64c_3\tau M_u,&
 \norm{\Pi B^{-1}b}&\ge r_\Pi=0.398c_3\sqrt\tau\,r_T.
 \end{aligned}
\end{equation}
\end{lemma}

By~\eqref{disc} and $r_T\le \norm{u(T)}\le2r_T$, we have
\[
 0.997r_T\le 0.997\norm{u(T)}\le\norm{S^\tau u_0}
 \le1.003\norm{u(T)}\le2.006r_T .
\]
Thus equations~\eqref{end-taylor} and~\eqref{kone} give
\[
 1\le\frac{\norm{\Pi B^{-1}b}}{r_\Pi}=\frac{(2/5)\norm{S^\tau u_0}}{0.398r_T}
 \le\frac{(2/5)\cdot2.006}{0.398}<3 .
\]
Since $1\le M_u\le M$ and $\tau\ge7$, we also have $1\le r,\kappa_\Pi\le\kappa$. This gives a projected linear system satisfying the assumptions of Section~\ref{sec:problem}.

The bounds $\kappa$ and $\kappa_\Pi$ in~\eqref{kone} differ by a factor of order $\sqrt\tau$. The first accounts for the solution at every time step, whereas the second involves only the component at the final time.

\subsection{Complexity analysis}\label{sec:cost}
\begin{theorem}[Quantum algorithm for time-independent ODEs]\label{thm}
Under the assumptions of Section~\ref{sec:problem1}, choose $d$ as in~\eqref{trunc}. There is a quantum algorithm that, with probability at least $2/3$, prepares a pure state $|\psi\rangle$ satisfying $\norm{|\psi\rangle-u(T)/\norm{u(T)}}\le\eps$.
The numbers of matrix queries and initial state queries satisfy
\begin{equation}\label{cost}
 Q_A=O\!\left(M(1+\alpha T)\left(\frac {M_u}{r_T}+\log\frac1\eps\right)\right),\qquad Q_0=O(M/r_T),
\end{equation}
where $M,M_u,r_T $ are defined as in \eqref{inputs}. With $b_c$ as in Lemma~\ref{lem:block}, we have
\begin{equation}\label{resources}
 \begin{aligned}
 \text{additional elementary gates}&=O\!\left((a+b_c)(1+\alpha T) M\left(\frac {M_u}{r_T}+\log\frac1\eps\right)+\frac {M}{r_T}\log N\right),\\
 \text{total qubits}&\le \lceil\log_2N\rceil+b_c+\max\{a,\log_2(d+1)\}+O(1).
 \end{aligned}
\end{equation}
More explicitly, let $R=M_u/r_T$ and $E=\max\{9,\ln(4/\eps)\}$. The following table gives upper bounds on both query counts.
\begin{center}
\renewcommand{\arraystretch}{1.2}
\begin{tabular}{@{}ccc@{}}
\toprule
Number of segments & Matrix queries $Q_A$ & Initial state queries $Q_0$\\
\midrule
$7\le\tau<20$ & $\tau M(300R+55E)$ & $103M/r_T$\\
$\tau\ge20$ & $\tau M(270R+45E)$ & $103M/r_T$\\
\bottomrule
\end{tabular}
\end{center}
\end{theorem}

\begin{remark}
If the bounds $M,M_u,r_T$ are sufficiently tight, then
\begin{align*}
Q_A&=O\!\left(\max_{0\le t\le T}\norm{e^{-tA}}(1+\alpha T)\left(\frac {\max_{0\le t\le T}\norm{u(t)}}{\norm{u(T)}}+\log\frac1\eps\right)\right),\\
Q_0&=O\left(\frac{\max_{0\le t\le T}\norm{e^{-tA}}}{\norm{u(T)}}\right).
\end{align*}
If the coefficient matrix $A$ satisfies the LCHS contractivity condition $A+A^\dag \succeq 0$, then $\norm{e^{-tA}}\leq 1$ for all $t$. In this case,
\begin{align*}
Q_A=O\!\left((1+\alpha T)\left(\frac {1}{\norm{u(T)}}+\log\frac1\eps\right)\right),\qquad
Q_0=O\left(\frac{1}{\norm{u(T)}}\right).
\end{align*}
\end{remark}

\begin{proof}
\parthead{(1) Output accuracy}
By~\eqref{end-taylor}, the target state of the projected linear system reduces to $S^\tau u_0/\norm{S^\tau u_0}$ when we discard the index register with value $(\tau,0)$. By Lemma~\ref{lem:disc},
\begin{equation}\label{taylor-state-error}
 \left\|\frac{S^\tau u_0}{\norm{S^\tau u_0}}-\frac{u(T)}{\norm{u(T)}}\right\|
 \le\frac{2\norm{S^\tau u_0-u(T)}}{\norm{u(T)}}\le\frac{\eps}{2}.
\end{equation}
Apply Theorem~\ref{thm:proj} to $B,b,\Pi$ with accuracy $\eps/2$. After discarding the index register, we obtain, with probability at least $2/3$, a pure state at distance at most $\eps/2+\eps/2=\eps$ from $u(T)/\norm{u(T)}$.

\parthead{(2) Matrix queries and initial state queries}
By Lemma~\ref{lem:block}, each query to the block-encoding of $B$ requires only one matrix query. To prepare $b$, we set the time and Taylor order registers to zero and apply $U_0$ once to the data register. It therefore suffices to substitute the four quantities in~\eqref{kone} into Theorem~\ref{thm:proj}. Here $E_B=E$, and since $c_3=8/3$ and $M/r_T\ge1$, we have
\[
 \frac{\kappa_\Pi}{r_\Pi}=\frac{3.60}{0.398c_3}\frac M{r_T}>2,\qquad
 N_B\le\left(16.5+25.32\cdot\frac{3.60}{0.398c_3}\right)\frac M{r_T}
 <102.385\frac M{r_T} .
\]
Also, $r=0.64c_3\tau M_u$, $\tau\ge7$, and $M_u\ge1$ give
\[
 D_B=\frac{35}{24}r+\frac{23}8
 \le F_\tau\tau M_u,\qquad F_\tau=\frac{112}{45}+\frac{23}{8\tau}.
\]
Combining~\eqref{queries} with $M_u\le M$ and $MR\ge1$ gives
\[
 Q_A\le\tau M\left[\left(102.385 F_\tau+\frac3\tau\right)R
                   +\max\{14F_\tau,10k_\tau\}E\right],\qquad
 Q_0\le103M/r_T .
\]
The quantity $F_\tau$ decreases with $\tau$. For $7\le\tau<20$, substituting $F_7$ and $k_\tau=5.5$ gives upper bounds of $300,55$ on the coefficients of $R,E$, respectively. For $\tau\ge20$, substituting $F_{20}$ and $k_\tau=4.5$ gives the corresponding bounds $270,45$. Equation~\eqref{cost} follows from $R\le2M_u/\norm{u(T)}$, $1/r_T\le2/\norm{u(T)}$, and $\tau=\Theta(1+\alpha T)$.

\parthead{(3) Elementary gate and qubit counts}
After padding the index space, we have $\lceil\log_2d_B\rceil=\lceil\log_2N\rceil+b_c$. Substituting $a_B$ from Lemma~\ref{lem:block} into~\eqref{mainres} gives the bound on the total number of qubits.
The reflection $I-2\Pi$ changes the sign only of the component with index $(\tau,0)$, so $g_\Pi=O(b_c)$. Each implementation of the block-encoding of $B$ requires $O(b_c)$ additional elementary gates. Using $\kappa_\Pi/r_\Pi=O(M/\norm{u(T)})$, $L_B=O(\tau M(M_u/\norm{u(T)}+\log(1/\eps)))$, and $M_u\ge1$ in~\eqref{mainres} gives the elementary gate bound in~\eqref{resources}.
\end{proof}

\section{Time-dependent linear ordinary differential equations}\label{sec:time}
\subsection{Problem statement and time discretization}\label{sec:problem2}
\parthead{Problem statement}
We now consider
\begin{equation}\label{td-ode}
 u'(t)=-A(t)u(t),\qquad u(0)=u_0,\qquad A(t)\in\mathbb C^{N\times N},\quad \norm{u_0}=1 .
\end{equation}
Let $\mathcal U(t,s)$ denote the propagator from $s$ to $t$, so that
\[
 \mathcal U(t,s)=\mathcal T\exp\left(-\int_s^t A(v)\,\dd v\right),\qquad
 u(t)=\mathcal U(t,0)u_0 .
\]
Here $\mathcal T$ denotes the time-ordering operator. We do not require the matrices at different times to commute, nor do we assume $A(t)+A(t)^\dagger\succeq0$. Given $T>0$ and $0<\eps\le1/4$, our goal is again to prepare, with probability at least $2/3$, a pure state satisfying $\norm{|\psi\rangle-u(T)/\norm{u(T)}}\le\eps$.

\parthead{Query model and assumptions}
Suppose we are given $\alpha>0$ and $V\ge0$ such that
\[
 \sup_{0\le t\le T}\norm{A(t)}\le\alpha,\qquad
 \operatorname{Var}_{[0,T]} A
 :=\sup_{0=t_0<\cdots<t_\ell=T}\sum_{k=1}^{\ell}\norm{A(t_k)-A(t_{k-1})}\le V .
\]
If $A(t)$ is continuously differentiable, we may take $V=\int_0^T\norm{A'(t)}\,\dd t$. We also allow jumps in $A(t)$, in which case we interpret~\eqref{td-ode} in the sense of the integral equation $u(t)=u_0-\int_0^t A(s)u(s)\,\dd s$.

Suppose we know $M,M_T,M_u,r_T$ satisfying
\begin{equation}\label{td-inputs}
 \begin{aligned}
 \sup_{0\le s\le t\le T}\norm{\mathcal U(t,s)}&\le M,\qquad&
 \sup_{0\le s\le T}\norm{\mathcal U(T,s)}&\le M_T\le M,\\
 \max_{0\le t\le T}\norm{u(t)}&\le M_u\le M,&
 0<r_T&\le \norm{u(T)}\le2r_T .
 \end{aligned}
\end{equation}
Again, write $R=M_u/r_T$. Then $1\le M_u/\norm{u(T)}\le R\le2M_u/\norm{u(T)}$. Starting at time $s$, we use $M$ to bound the solution at all later times. If we only need a bound at the final time, we can use $M_T$. When $A(t)=A$, we have $\mathcal U(T,s)=e^{-(T-s)A}$, so the two suprema coincide. For a time-dependent equation, the second supremum can be smaller. Without further information, we may take $M_T=M$.

\parthead{Time discretization}
Again, divide $[0,T]$ into $\tau=\max\{7,\lceil2\alpha T\rceil\}$ equal segments. In this section, $h=T/\tau$ denotes the length of each segment, so $\alpha h\le1/2$. Subdivide each segment into $D$ equal subintervals of length $\delta=h/D$, where $D$ is the smallest power of two satisfying
\begin{equation}\label{td-mesh}
 D\ge\max\left\{1,\frac{32hMR(V+\alpha^2T)}{\eps}\right\}.
\end{equation}
Let $t_k=k\delta$. We are given the matrix oracle
\begin{equation}\label{td-oracle}
 U_A\in(\alpha,a,0)\BE\left(\sum_{k=0}^{\tau D-1}|k\rangle\langle k|\otimes A(k\delta)\right).
\end{equation}
A call to $U_A$ on a superposition of time indices counts as one matrix query. If $\tau D$ is not a power of two, we may use the identity on the unused time indices. The unitary $U_0$ and the conventions for counting both types of queries are the same as in the previous section.

Let $v_k$ denote the numerical solution at the grid point $t_k$ obtained by Euler's method, so that
\[
 v_0=u_0,\qquad v_{k+1}=E_kv_k,\qquad E_k=I-\delta A(t_k)\quad(0\le k<\tau D).
\]
For $0\le\ell\le k\le\tau D$, define the discrete propagator from $t_\ell$ to $t_k$ by
\[
 G_{k,\ell}=E_{k-1}\cdots E_\ell\quad(\ell<k),\qquad G_{k,k}=I.
\]
Then $v_k=G_{k,0}u_0$.

In the following lemma, we compute the norm bounds and discretization error. The proofs of the lemmas in this section are given in Appendix~\ref{app:td-mat}.
\begin{lemma}\label{lem:td-disc}
Choose $D$ as in~\eqref{td-mesh}. For $0\le\ell\le k\le\tau D$, we have
\begin{equation}\label{td-disc}
 \begin{aligned}
 \norm{G_{k,\ell}}&\le2M,\qquad&
 \norm{G_{\tau D,\ell}}&\le2M_T,\\
 \norm{v_k-u(t_k)}&\le\frac{\eps r_T}{16},&
 \norm{\frac{v_{\tau D}}{\norm{v_{\tau D}}}-\frac{u(T)}{\norm{u(T)}}}&\le\frac{\eps}{8}.
 \end{aligned}
\end{equation}
\end{lemma}

\subsection{Reduction to a projected linear system}
\parthead{Writing the recurrence within each segment as a sum}
Consider the case $A(t)\equiv0$. Writing $v_0=u_0$ and the $\tau D$ equations $v_{k+1}-v_k=0$ as a linear system in time order gives the coefficient matrix and its inverse
\[
 L=\begin{pmatrix}
 I   &        &        &   \\
 -I  & I      &        &   \\
     & \ddots & \ddots &   \\
     &        & -I     & I
 \end{pmatrix},\qquad
 L^{-1}=\begin{pmatrix}
 I      &        &        &   \\
 I      & I      &        &   \\
 \vdots & \vdots & \ddots &   \\
 I      & I      & \cdots & I
 \end{pmatrix}.
\]
Here $\norm L\le2$ and $\norm{L^{-1}}=\Theta(\tau D)$. When we apply Theorem~\ref{thm:proj} to $L/2$, the term $\kappa\log(1/\eps)$ in the matrix query bound contains a factor $D=\Theta(1/\eps)$, so this estimate is no longer $O(\log (1/\eps))$.

We use Low's Volterra discretization~\cite[Section~6.4, Eqs.~(6.190)--(6.203)]{mqsp}.
Define the boundary variables $x_j=\sqrt\tau\,v_{jD}$ for $0\le j\le\tau$ and the internal variables $Y_{j,k}=\sqrt{\tau/D}\,v_{jD+k}$ for $0\le j<\tau$, $0\le k<D$. Summing the Euler recurrence in segment $j$ over the first $k$ steps and over all $D$ steps gives
\begin{equation}\label{td-sum}
 \begin{aligned}
 Y_{j,k}&=\frac{x_j}{\sqrt D}
    -\frac hD\sum_{\ell=0}^{k-1} A(jh+\ell\delta)Y_{j,\ell},
    \qquad 0\le k<D,\\
 x_{j+1}&=x_j-\frac h{\sqrt D}\sum_{\ell=0}^{D-1} A(jh+\ell\delta)Y_{j,\ell}.
 \end{aligned}
\end{equation}
Stack $Y_{j,0},\ldots,Y_{j,D-1}$ in that order to form the column vector $Y_j$. Define
\[
 P=\frac1{\sqrt D}\begin{pmatrix}
 I_N\\ I_N\\ \vdots\\ I_N
 \end{pmatrix},\qquad
 J=\frac1D\begin{pmatrix}
 0      & 0      & \cdots & 0      \\
 I_N    & 0      & \cdots & 0      \\
 \vdots & \ddots & \ddots & \vdots \\
 I_N    & \cdots & I_N    & 0
 \end{pmatrix},\qquad
 \mathcal A_j=\diag_{0\le k<D}\big(A(jh+k\delta)\big).
\]
Here $P\in\mathbb C^{DN\times N}$ satisfies $P^\dagger P=I_N$, and $J,\mathcal A_j\in\mathbb C^{DN\times DN}$. In matrix form,~\eqref{td-sum} becomes
\[
 (I+hJ\mathcal A_j)Y_j=Px_j,\qquad
 x_{j+1}=x_j-hP^\dagger\mathcal A_jY_j .
\]
Every row sum and every column sum of $J$ is at most $1$, so $\norm{hJ\mathcal A_j}\le h\alpha\le1/2$. Thus $\norm{(I+hJ\mathcal A_j)^{-1}}$ is at most $2$ regardless of the number of sample points in a segment.

\parthead{\phantomsection\label{tech:volterra}Constructing the linear system}
Since $v_0=u_0$, we have $x_0=\sqrt\tau\,u_0$. Arrange the unknowns in the order $x_0,Y_0,x_1,Y_1,\ldots,x_{\tau-1},Y_{\tau-1},x_\tau$ and denote the resulting vector by $Y$. Set $b=(u_0^\top,0,\ldots,0)^\top$. For any $Y$ partitioned in this way, define $B$ by
\begin{equation}\label{td-system}
 \begin{alignedat}{2}
 (4BY)_{x_0}&=x_0/\sqrt\tau,\\
 (4BY)_{Y_j}&=(I+hJ\mathcal A_j)Y_j-Px_j,
       &\qquad& 0\le j<\tau,\\
 (4BY)_{x_{j+1}}&=x_{j+1}-x_j+hP^\dagger\mathcal A_jY_j,
       &&0\le j<\tau .
 \end{alignedat}
\end{equation}
The linear system corresponding to the recurrence is therefore $4BY=b$.

\parthead{Choosing the projection}
Use $(j,0,0)$ as the block index of $x_j$ and $(j,1,k)$ as the block index of $Y_{j,k}$. Set $\Pi=|\tau,0,0\rangle\langle\tau,0,0|\otimes I_N$. Since $B^{-1}b=4Y$, we have
\begin{equation}\label{td-x}
 \Pi B^{-1}b=4|\tau,0,0\rangle\otimes x_\tau
 =4\sqrt\tau\,|\tau,0,0\rangle\otimes v_{\tau D}.
\end{equation}

In the next two lemmas, we give the block-encoding for $B$ and bound the four quantities of~\eqref{promises}.
The proofs are in Appendix~\ref{app:td-mat}.

\begin{lemma}\label{lem:td-block}
Let $b_c=\lceil\log_2(\tau+1)\rceil+\log_2D+1$. Then $\norm B\le1$, and we can implement $U_B\in(1,a_B,0)\BE(B)$ with one call to controlled $U_A$ and $O(b_c)$ additional elementary gates, where $a_B=\max\{a,\log_2D\}+O(1)$.
\end{lemma}

\begin{lemma}\label{lem:td-inv}
The matrix $B$ is invertible, and
\begin{equation}\label{td-k}
 \begin{aligned}
 \norm{B^{-1}}&\le\kappa=48\tau M,&
 \norm{\Pi B^{-1}}&\le \kappa_\Pi=8\sqrt{3\tau}\,M_T,\\
 \norm{B^{-1}b}&\le r=6\tau M_u,&
 \norm{\Pi B^{-1}b}&\ge r_\Pi=4\sqrt\tau(1-\eps/16)r_T .
 \end{aligned}
\end{equation}
\end{lemma}

All four parameters in~\eqref{td-k} are independent of $D$. To make the discretization error sufficiently small, we may need a large value of $D$ in~\eqref{td-mesh}. This increases only the number of qubits in the time index register and the number of elementary gates needed to manipulate the indices.

\Needspace{10\baselineskip}
\subsection{Complexity analysis}\label{sec:timecost}
\begin{theorem}[Quantum algorithm for time-dependent ODEs]\label{thm:td}
Under the assumptions of Section~\ref{sec:problem2}, choose $D$ as in~\eqref{td-mesh}. There is a quantum algorithm that, with probability at least $2/3$, prepares a pure state $|\psi\rangle$ satisfying $\norm{|\psi\rangle-u(T)/\norm{u(T)}}\le\eps$. The numbers of matrix queries and initial state queries satisfy
\begin{equation}\label{td-cost}
 Q_A=O\!\left((1+\alpha T)\left(\frac{M_T M_u}{r_T}+M\log\frac1\eps\right)\right),\qquad Q_0=O(M_T/r_T),
\end{equation}
where $M,M_T,M_u,r_T $ are defined as in \eqref{td-inputs}.
With $b_c$ as in Lemma~\ref{lem:td-block}, we have
\begin{equation}\label{td-gates}
 \begin{aligned}
 \text{additional elementary gates}&=O\!\left((a+b_c)(1+\alpha T)\left(\frac{M_T M_u}{r_T}+M\log\frac1\eps\right)+\frac{M_T}{r_T}\log N\right),\\
 \text{total qubits}&\le \lceil\log_2N\rceil+b_c+\max\{a,\log_2D\}+O(1).
 \end{aligned}
\end{equation}
\end{theorem}

\begin{remark}
(1) If the bounds $M,M_T,M_u$ are sufficiently tight, then
\begin{align*}
 Q_A&=O\!\left((1+\alpha T)\left(
 \sup_{0\le s\le T}\norm{\mathcal U(T,s)}
 \frac{\max_{0\le t\le T}\norm{u(t)}}{\norm{u(T)}}
 +\sup_{0\le s\le t\le T}\norm{\mathcal U(t,s)}
 \log\frac1\eps\right)\right),\\
 Q_0&=O\!\left(\frac{\sup_{0\le s\le T}\norm{\mathcal U(T,s)}}{\norm{u(T)}}\right).
\end{align*}
If the LCHS contractivity condition $A(t)+A(t)^\dagger\succeq0$ holds for every $t\in[0,T]$, then $\norm{\mathcal U(t,s)}\le1$ for all $0\le s\le t\le T$. In this case, we may take $M=M_T=M_u=1$, which gives
\begin{align*}
 Q_A=O\!\left((1+\alpha T)\left(\frac1{\norm{u(T)}}+\log\frac1\eps\right)\right),\qquad
 Q_0=O\!\left(\frac1{\norm{u(T)}}\right).
\end{align*}
(2) Since $M_T$ can be much smaller than $M$, replacing $M M_u/\norm{u(T)}$ by $M_T M_u/\norm{u(T)}$ in the matrix query bound in~\eqref{td-cost} can give a substantial improvement. For example, take $T=2s$ with $s>0$ and let
\[
 A(t)=
 \begin{cases}
 -I,&0\le t<s,\\
 I,&s\le t\le 2s.
 \end{cases}
\]
The norm of the solution grows by a factor of $e^s$ in the first half of the interval and returns to its initial value in the second half. Thus, for any unit initial vector, the tightest bounds give
\[
 M=M_u=e^s,\qquad M_T=\norm{u(T)}=1.
\]
In this example, the factor $M_T M_u/\norm{u(T)}$ in~\eqref{td-cost} is $e^s$. Using only $M$ to bound this term would give $e^{2s}$.
\end{remark}

\begin{proof}
\parthead{(1) Output accuracy}
By~\eqref{td-disc}, \eqref{td-x}, and~\eqref{td-k}, together with $r_T\le \norm{u(T)}\le2r_T$, we have
\[
 1\le \frac{\norm{\Pi B^{-1}b}}{r_\Pi}=\frac{\norm{v_{\tau D}}}{(1-\eps/16)r_T}
 \le\frac{2+\eps/16}{1-\eps/16}<3 .
\]
Since $1\le M_u,M_T\le M$ and $\tau\ge7$, the four bounds in Lemma~\ref{lem:td-inv} satisfy the assumptions of Section~\ref{sec:problem}. Apply Theorem~\ref{thm:proj} to $B,b$ and $\Pi$ with accuracy $\eps/2$. On success, we discard the index register with value $(\tau,0,0)$. By~\eqref{td-x}, the resulting pure state is at distance at most $\eps/2$ from $v_{\tau D}/\norm{v_{\tau D}}$. By~\eqref{td-disc}, its distance from $u(T)/\norm{u(T)}$ is at most $\eps/2+\eps/8<\eps$.

\parthead{(2) Matrix queries and initial state queries}
Substituting~\eqref{td-k} into Theorem~\ref{thm:proj} gives
\[
 \frac{\kappa_\Pi}{r_\Pi}=O(M_T/r_T),\qquad
 \frac{r \kappa_\Pi}{r_\Pi}+\kappa\log\frac2\eps
 =O\!\left(\tau\left(\frac{M_T M_u}{r_T}+M\log\frac1\eps\right)\right).
\]
By Lemma~\ref{lem:td-block}, each query to the block-encoding of $B$ requires only one matrix query. To prepare $b$, we initialize the index register to the block index of $x_0$ and apply $U_0$ once. This gives~\eqref{td-cost}.

\parthead{(3) Elementary gate and qubit counts}
After padding the index space, we have $\lceil\log_2d_B\rceil=\lceil\log_2N\rceil+b_c$. Substituting $a_B$ from Lemma~\ref{lem:td-block} into~\eqref{mainres} gives the bound on the total number of qubits. The reflection $I-2\Pi$ changes the sign only of the component with index $(\tau,0,0)$, so $g_\Pi=O(b_c)$. Each implementation of $U_B$ requires $O(b_c)$ additional elementary gates. Using $a_B=O(a+b_c)$ and $M_u\ge1$ in~\eqref{mainres} gives the elementary gate bound in~\eqref{td-gates}.
\end{proof}

\Needspace{13\baselineskip}
\section*{Acknowledgments}
\addcontentsline{toc}{section}{Acknowledgments}

J.-P.L. acknowledges support from the Quantum Science and Technology National Science and Technology Major Project under Grant No.~2024ZD0300500, the Excellent Young Scientists Fund Program, start-up funding from Tsinghua University, and the Beijing Institute of Mathematical Sciences and Applications.

Our original goal was to solve linear ODEs without assuming dissipativity or contraction. Liang and Liu have developed a quantum algorithm that integrates short-time evolution onto dilated linear system and apply QLSA (similar as Section \ref{sec:const}). The original quantum algorithm has achieved a near-optimal complexity $\alpha TMR\log (1/\eps)$ for noncontractive ODEs, which matches the MQSP. 

We guess a better additive complexity should be reached. So we began to improve our original method with GPT 6.2. Next, GPT 6.3 proposed using residual correction to refine a rough approximation. This idea allowed us to replace the product of the norm ratio and $\log(1/\eps)$ in the matrix query bound by their sum. We then worked out how to use singular value amplification to reduce the number of queries to the initial state preparation oracle. After several further refinements, we obtained our algorithm for time-independent linear ODEs.
We next extended the method to time-dependent linear ODEs. 

In both ODE algorithms, we needed only the block of the linear system solution corresponding to the final time. So we could replace the projection onto this block by an arbitrary orthogonal projection. Then Liang and Liu formulate the projected linear system problem and develop an algorithm for it with an additive query bound. So the first result we present in this paper was the last one we obtained. 

We sincerely thank GPTs for its crucial role in extanding and improving our original ideas in this paper.

\phantomsection
\addcontentsline{toc}{section}{References}
\bibliographystyle{unsrt}
\begingroup
\renewcommand{\baselinestretch}{1.14}\normalsize
\IfFileExists{references.bib}{\bibliography{references}}{\bibliography{references}}

@inproceedings{qsvt,
  author    = {Gily{\'e}n, A. and Su, Y. and Low, G. H. and Wiebe, N.},
  title     = {Quantum singular value transformation and beyond: exponential improvements for quantum matrix arithmetics},
  booktitle = {\href{https://doi.org/10.1145/3313276.3316366}{Proceedings of the 51st Annual ACM SIGACT Symposium on Theory of Computing (STOC 2019)}},
  pages     = {193--204},
  publisher = {ACM},
  year      = {2019},
  doi       = {10.1145/3313276.3316366},
  note      = {Numbered results refer to the full version}
}

@article{gjl,
  author  = {Gao, M. and Ji, Z. and Liu, C.},
  title   = {Simultaneously query-optimal quantum linear-system algorithm},
  journal = {\href{https://arxiv.org/abs/2609.33686v1}{arXiv preprint arXiv:2609.33686v1}},
  year    = {2026}
}

@article{mqsp,
  author  = {Low, G. H.},
  title   = {Multivariate quantum signal processing},
  journal = {\href{https://arxiv.org/abs/2610.01125}{arXiv preprint arXiv:2610.01125}},
  year    = {2026}
}

@article{barenco,
  author  = {Barenco, A. and Bennett, C. H. and Cleve, R. and DiVincenzo, D. P. and Margolus, N. and Shor, P. and Sleator, T. and Smolin, J. A. and Weinfurter, H.},
  title   = {Elementary gates for quantum computation},
  journal = {\href{https://doi.org/10.1103/PhysRevA.52.3457}{Physical Review A}},
  volume  = {52},
  number  = {5},
  pages   = {3457--3467},
  year    = {1995},
  doi     = {10.1103/PhysRevA.52.3457}
}

@incollection{aa,
  author    = {Brassard, G. and H{\o}yer, P. and Mosca, M. and Tapp, A.},
  title     = {Quantum amplitude amplification and estimation},
  editor    = {Lomonaco, Jr., S. J. and Brandt, H. E.},
  booktitle = {\href{https://doi.org/10.1090/conm/305/05215}{Quantum Computation and Information}},
  series    = {Contemporary Mathematics},
  volume    = {305},
  pages     = {53--74},
  publisher = {American Mathematical Society},
  year      = {2002},
  doi       = {10.1090/conm/305/05215}
}

@article{dlx,
  author  = {Dong, D. and Li, Y. and Xue, J.},
  title   = {Products between block-encodings},
  journal = {\href{https://doi.org/10.1016/j.jcp.2026.115592}{Journal of Computational Physics}},
  volume  = {570},
  pages   = {115592},
  year    = {2027},
  doi     = {10.1016/j.jcp.2026.115592}
}

@article{cuccaro,
  author  = {Cuccaro, S. A. and Draper, T. G. and Kutin, S. A. and Moulton, D. P.},
  title   = {A new quantum ripple-carry addition circuit},
  journal = {\href{https://arxiv.org/abs/quant-ph/0410184}{arXiv preprint arXiv:quant-ph/0410184}},
  year    = {2004}
}

@article{luoli,
  author  = {Luo, J. and Li, L.},
  title   = {A linear-size, logarithmic-depth quantum constant adder with one dirty ancilla},
  journal = {\href{https://arxiv.org/abs/2612.03014}{arXiv preprint arXiv:2612.03014}},
  year    = {2026}
}

@article{hhl,
  author  = {Harrow, A. W. and Hassidim, A. and Lloyd, S.},
  title   = {Quantum algorithm for solving linear systems of equations},
  journal = {\href{https://doi.org/10.1103/PhysRevLett.103.150502}{Physical Review Letters}},
  volume  = {103},
  number  = {15},
  pages   = {150502},
  year    = {2009},
  doi     = {10.1103/PhysRevLett.103.150502}
}

@article{lowsu,
  author  = {Low, G. H. and Su, Y.},
  title   = {Quantum linear system algorithm with optimal queries to initial state preparation},
  journal = {\href{https://doi.org/10.22331/q-2026-03-23-2041}{Quantum}},
  volume  = {10},
  pages   = {2041},
  year    = {2026},
  doi     = {10.22331/q-2026-03-23-2041}
}

@article{bcow,
  author  = {Berry, D. W. and Childs, A. M. and Ostrander, A. and Wang, G.},
  title   = {Quantum algorithm for linear differential equations with exponentially improved dependence on precision},
  journal = {\href{https://doi.org/10.1007/s00220-017-3002-y}{Communications in Mathematical Physics}},
  volume  = {356},
  number  = {3},
  pages   = {1057--1081},
  year    = {2017},
  doi     = {10.1007/s00220-017-3002-y}
}

@article{krovi,
  author  = {Krovi, H.},
  title   = {Improved quantum algorithms for linear and nonlinear differential equations},
  journal = {\href{https://doi.org/10.22331/q-2023-02-02-913}{Quantum}},
  volume  = {7},
  pages   = {913},
  year    = {2023},
  doi     = {10.22331/q-2023-02-02-913}
}

@article{flt,
  author  = {Fang, D. and Lin, L. and Tong, Y.},
  title   = {Time-marching based quantum solvers for time-dependent linear differential equations},
  journal = {\href{https://doi.org/10.22331/q-2023-03-20-955}{Quantum}},
  volume  = {7},
  pages   = {955},
  year    = {2023},
  doi     = {10.22331/q-2023-03-20-955}
}

@article{all,
  author  = {An, D. and Liu, J.-P. and Lin, L.},
  title   = {Linear combination of {Hamiltonian} simulation for nonunitary dynamics with optimal state preparation cost},
  journal = {\href{https://doi.org/10.1103/PhysRevLett.131.150603}{Physical Review Letters}},
  volume  = {131},
  number  = {15},
  pages   = {150603},
  year    = {2023},
  doi     = {10.1103/PhysRevLett.131.150603}
}

@article{lowsomma,
  author  = {Low, G. H. and Somma, R. D.},
  title   = {Optimal quantum simulation of linear non-unitary dynamics},
  journal = {\href{https://arxiv.org/abs/2508.19238}{arXiv preprint arXiv:2508.19238}},
  year    = {2025}
}

@article{cks,
  author  = {Childs, A. M. and Kothari, R. and Somma, R. D.},
  title   = {Quantum algorithm for systems of linear equations with exponentially improved dependence on precision},
  journal = {\href{https://doi.org/10.1137/16M1087072}{SIAM Journal on Computing}},
  volume  = {46},
  number  = {6},
  pages   = {1920--1950},
  year    = {2017},
  doi     = {10.1137/16M1087072}
}

@article{costa,
  author  = {Costa, P. C. S. and An, D. and Sanders, Y. R. and Su, Y. and Babbush, R. and Berry, D. W.},
  title   = {Optimal scaling quantum linear-systems solver via discrete adiabatic theorem},
  journal = {\href{https://doi.org/10.1103/PRXQuantum.3.040303}{PRX Quantum}},
  volume  = {3},
  number  = {4},
  pages   = {040303},
  year    = {2022},
  doi     = {10.1103/PRXQuantum.3.040303}
}

@article{dalzell,
  author  = {Dalzell, A. M.},
  title   = {A shortcut to an optimal quantum linear system solver},
  journal = {\href{https://arxiv.org/abs/2406.12086}{arXiv preprint arXiv:2406.12086}},
  year    = {2024}
}

@article{bcdyson,
  author  = {Berry, D. W. and Costa, P. C. S.},
  title   = {Quantum algorithm for time-dependent differential equations using {Dyson} series},
  journal = {\href{https://doi.org/10.22331/q-2024-06-13-1369}{Quantum}},
  volume  = {8},
  pages   = {1369},
  year    = {2024},
  doi     = {10.22331/q-2024-06-13-1369}
}

@article{alwz,
  author  = {An, D. and Liu, J.-P. and Wang, D. and Zhao, Q.},
  title   = {Quantum differential equation solvers: limitations and fast-forwarding},
  journal = {\href{https://doi.org/10.1007/s00220-025-05358-7}{Communications in Mathematical Physics}},
  volume  = {406},
  number  = {8},
  pages   = {189},
  year    = {2025},
  doi     = {10.1007/s00220-025-05358-7}
}

@article{carleman,
  author  = {Liu, J.-P. and Kolden, H. {\O}. and Krovi, H. K. and Loureiro, N. F. and Trivisa, K. and Childs, A. M.},
  title   = {Efficient quantum algorithm for dissipative nonlinear differential equations},
  journal = {\href{https://doi.org/10.1073/pnas.2026805118}{Proceedings of the National Academy of Sciences}},
  volume  = {118},
  number  = {35},
  pages   = {e2026805118},
  year    = {2021},
  doi     = {10.1073/pnas.2026805118}
}

@article{lchm,
  author  = {Wang, Y. and Liang, Y. and Chen, H. and Liu, J.-P.},
  title   = {Optimal quantum eigenvalue transformation via linear combinations of {Hermitian} matrices},
  journal = {\href{https://arxiv.org/abs/2607.25812}{arXiv preprint arXiv:2607.25812}},
  year    = {2026}
}

@inproceedings{ambainis,
  author    = {Ambainis, A.},
  title     = {Variable time amplitude amplification and quantum algorithms for linear algebra problems},
  booktitle = {\href{https://doi.org/10.4230/LIPIcs.STACS.2012.636}{29th International Symposium on Theoretical Aspects of Computer Science (STACS 2012)}},
  series    = {Leibniz International Proceedings in Informatics},
  volume    = {14},
  pages     = {636--647},
  publisher = {Schloss Dagstuhl -- Leibniz-Zentrum f{\"u}r Informatik},
  year      = {2012},
  doi       = {10.4230/LIPIcs.STACS.2012.636}
}

@article{brsl,
  author  = {Berry, D. W. and Rawat, A. and Simon, S. and Low, G. H.},
  title   = {Root-sparsity scaling for {Hamiltonian} simulation, differential equations and linear-system solvers},
  journal = {\href{https://arxiv.org/abs/2610.02939}{arXiv preprint arXiv:2610.02939}},
  year    = {2026}
}

@article{jly,
  author  = {Jin, S. and Liu, N. and Yu, Y.},
  title   = {Quantum simulation of partial differential equations via {Schr\"odingerization}},
  journal = {\href{https://doi.org/10.1103/PhysRevLett.133.230602}{Physical Review Letters}},
  volume  = {133},
  number  = {23},
  pages   = {230602},
  year    = {2024},
  doi     = {10.1103/PhysRevLett.133.230602}
}

@article{jlytechnical,
  author  = {Jin, S. and Liu, N. and Yu, Y.},
  title   = {Quantum simulation of partial differential equations: Applications and detailed analysis},
  journal = {\href{https://doi.org/10.1103/PhysRevA.108.032603}{Physical Review A}},
  volume  = {108},
  number  = {3},
  pages   = {032603},
  year    = {2023},
  doi     = {10.1103/PhysRevA.108.032603}
}

@article{cgwz,
  author  = {Chen, B. and Gao, M. and Wang, X. and Zhou, S.},
  title   = {Time-dependent {Hamiltonian} simulation with optimal query complexity},
  journal = {\href{https://arxiv.org/abs/2608.06094}{arXiv preprint arXiv:2608.06094}},
  year    = {2026}
}

@inproceedings{cgj,
  author    = {Chakraborty, S. and Gily{\'e}n, A. and Jeffery, S.},
  title     = {The power of block-encoded matrix powers: improved regression techniques via faster {Hamiltonian} simulation},
  booktitle = {\href{https://doi.org/10.4230/LIPIcs.ICALP.2019.33}{46th International Colloquium on Automata, Languages, and Programming (ICALP 2019)}},
  series    = {Leibniz International Proceedings in Informatics},
  volume    = {132},
  pages     = {33:1--33:14},
  publisher = {Schloss Dagstuhl -- Leibniz-Zentrum f{\"u}r Informatik},
  year      = {2019},
  doi       = {10.4230/LIPIcs.ICALP.2019.33}
}

@article{sso,
  author  = {Suba{\c{s}}{\i}, Y. and Somma, R. D. and Orsucci, D.},
  title   = {Quantum algorithms for systems of linear equations inspired by adiabatic quantum computing},
  journal = {\href{https://doi.org/10.1103/PhysRevLett.122.060504}{Physical Review Letters}},
  volume  = {122},
  number  = {6},
  pages   = {060504},
  year    = {2019},
  doi     = {10.1103/PhysRevLett.122.060504}
}

@article{anlin,
  author  = {An, D. and Lin, L.},
  title   = {Quantum linear system solver based on time-optimal adiabatic quantum computing and quantum approximate optimization algorithm},
  journal = {\href{https://doi.org/10.1145/3498331}{ACM Transactions on Quantum Computing}},
  volume  = {3},
  number  = {2},
  pages   = {5:1--5:28},
  year    = {2022},
  doi     = {10.1145/3498331}
}

@article{lintong,
  author  = {Lin, L. and Tong, Y.},
  title   = {Optimal polynomial based quantum eigenstate filtering with application to solving quantum linear systems},
  journal = {\href{https://doi.org/10.22331/q-2020-11-11-361}{Quantum}},
  volume  = {4},
  pages   = {361},
  year    = {2020},
  doi     = {10.22331/q-2020-11-11-361}
}

@article{cmp,
  author  = {Chakraborty, S. and Morolia, A. and Peduri, A.},
  title   = {Quantum regularized least squares},
  journal = {\href{https://doi.org/10.22331/q-2023-04-27-988}{Quantum}},
  volume  = {7},
  pages   = {988},
  year    = {2023},
  doi     = {10.22331/q-2023-04-27-988}
}

@article{jlp,
  author  = {Jennings, D. and Lostaglio, M. and Pallister, S. and Sornborger, A. T. and Suba{\c{s}}{\i}, Y.},
  title   = {Randomized adiabatic quantum linear solver algorithm with optimal complexity scaling and detailed running costs},
  journal = {\href{https://doi.org/10.1103/1xkb-22cc}{PRX Quantum}},
  volume  = {6},
  number  = {4},
  pages   = {040373},
  year    = {2025},
  doi     = {10.1103/1xkb-22cc}
}

@inproceedings{cr,
  author    = {Cunningham, J. and Roland, J.},
  title     = {Eigenpath traversal by {Poisson}-distributed phase randomisation},
  booktitle = {\href{https://doi.org/10.4230/LIPIcs.TQC.2024.7}{19th Conference on the Theory of Quantum Computation, Communication and Cryptography (TQC 2024)}},
  series    = {Leibniz International Proceedings in Informatics},
  volume    = {310},
  pages     = {7:1--7:20},
  publisher = {Schloss Dagstuhl -- Leibniz-Zentrum f{\"u}r Informatik},
  year      = {2024},
  doi       = {10.4230/LIPIcs.TQC.2024.7}
}

@article{liqlsa,
  author  = {Li, J.},
  title   = {A new quantum linear system algorithm beyond the condition number and its application to solving multivariate polynomial systems},
  journal = {\href{https://arxiv.org/abs/2510.05588}{arXiv preprint arXiv:2510.05588}},
  year    = {2025}
}

@article{dls,
  author  = {Dalzell, A. M. and Li, J. and Su, Y.},
  title   = {Faster quantum linear system solver beyond the condition number},
  journal = {\href{https://arxiv.org/abs/2607.07691}{arXiv preprint arXiv:2607.07691}},
  year    = {2026}
}

@article{shang,
  author  = {Shang, Z.-X.},
  title   = {A simple quantum linear-system solver via dissipation},
  journal = {\href{https://arxiv.org/abs/2609.12284}{arXiv preprint arXiv:2609.12284}},
  year    = {2026}
}

@article{yyzlc,
  author  = {Yang, Y. and Yu, Y. and Zhang, L.},
  title   = {Linear combination of {Schr\"odingerization} for quantum linear systems with optimal matrix-query complexity},
  journal = {\href{https://arxiv.org/abs/2609.19676}{arXiv preprint arXiv:2609.19676}},
  year    = {2026}
}

@article{yyzsch,
  author  = {Zhang, L. and Yang, Y. and Yu, Y.},
  title   = {{Schr\"odingerization} for quantum linear systems problems},
  journal = {\href{https://arxiv.org/abs/2609.25660}{arXiv preprint arXiv:2609.25660}},
  year    = {2026}
}

@article{acl,
  author  = {An, D. and Childs, A. M. and Lin, L.},
  title   = {Quantum algorithm for linear non-unitary dynamics with near-optimal dependence on all parameters},
  journal = {\href{https://doi.org/10.1007/s00220-025-05509-w}{Communications in Mathematical Physics}},
  volume  = {407},
  number  = {1},
  pages   = {19},
  year    = {2026},
  doi     = {10.1007/s00220-025-05509-w}
}

@article{acly,
  author  = {An, D. and Childs, A. M. and Lin, L. and Ying, L.},
  title   = {{Laplace} transform--based quantum eigenvalue transformation via linear combination of {Hamiltonian} simulation},
  journal = {\href{https://doi.org/10.1137/24M1720160}{SIAM Journal on Computing}},
  volume  = {55},
  number  = {2},
  pages   = {376--409},
  year    = {2026},
  doi     = {10.1137/24M1720160}
}

@article{infinitelchs,
  author  = {Lu, R. and Li, H.-E. and Liu, Z. and Liu, J.-P.},
  title   = {Infinite-dimensional extension of the linear combination of {Hamiltonian} simulation: theorems and applications},
  journal = {\href{https://arxiv.org/abs/2502.19688}{arXiv preprint arXiv:2502.19688}},
  year    = {2025}
}

@article{randomlchs,
  author  = {Yang, S. and Liu, J.-P.},
  title   = {Circuit-efficient randomized quantum simulation of non-unitary dynamics with observable-driven and symmetry-aware designs},
  journal = {\href{https://arxiv.org/abs/2509.08030}{arXiv preprint arXiv:2509.08030}},
  year    = {2025}
}

@article{liangliu,
  author  = {Liang, Y. and Liu, J.-P.},
  title   = {Structure-preserving quantum method of lines for evolutionary {PDEs} with mixed boundary conditions},
  journal = {\href{https://arxiv.org/abs/2606.03407}{arXiv preprint arXiv:2606.03407}},
  year    = {2026}
}

@article{aat,
  author  = {Aftab, J. and An, D. and Trivisa, K.},
  title   = {Linear combination of {Hamiltonian} simulation with commutator scaling},
  journal = {\href{https://arxiv.org/abs/2606.11475}{arXiv preprint arXiv:2606.11475}},
  year    = {2026}
}

@article{nyweyl,
  author  = {Ni, H. and Ying, L.},
  title   = {Quantum eigenvalue transformation via linear combination of {Hamiltonian} simulation: a {Weyl} calculus approach},
  journal = {\href{https://arxiv.org/abs/2606.29848}{arXiv preprint arXiv:2606.29848}},
  year    = {2026}
}

@article{nyoptimal,
  author  = {Ni, H. and Ying, L.},
  title   = {Optimal linear combination of {Hamiltonian} simulation for dissipative dynamics},
  journal = {\href{https://arxiv.org/abs/2610.39541}{arXiv preprint arXiv:2610.39541}},
  year    = {2026}
}

@article{bjy,
  author  = {Belovs, A. and Jeffery, S. and Yolcu, D.},
  title   = {Taming quantum time complexity},
  journal = {\href{https://doi.org/10.22331/q-2024-08-23-1444}{Quantum}},
  volume  = {8},
  pages   = {1444},
  year    = {2024},
  doi     = {10.22331/q-2024-08-23-1444}
}

@book{higham2002,
  author    = {Higham, N. J.},
  title     = {Accuracy and Stability of Numerical Algorithms},
  publisher = {\href{https://doi.org/10.1137/1.9780898718027}{Society for Industrial and Applied Mathematics}},
  edition   = {second},
  year      = {2002}
}

@article{afjllw,
  author  = {Liu, J.-P. and An, D. and Fang, D. and Wang, J. and Low, G. H. and Jordan, S.},
  title   = {Efficient quantum algorithm for nonlinear reaction--diffusion equations and energy estimation},
  journal = {\href{https://doi.org/10.1007/s00220-023-04857-9}{Communications in Mathematical Physics}},
  volume  = {404},
  number  = {2},
  pages   = {963--1020},
  year    = {2023},
  doi     = {10.1007/s00220-023-04857-9}
}

@article{lisde,
  author  = {Li, X. and Catli, A. B. and Lim, H. K. and Pocrnic, M. and An, D. and Liu, J.-P. and Wiebe, N.},
  title   = {Efficient quantum simulation for nonlinear stochastic differential equations},
  journal = {\href{https://doi.org/10.1103/bzgr-bq2s}{Physical Review Research}},
  year    = {2026},
  doi     = {10.1103/bzgr-bq2s},
  note    = {Accepted for publication on 23 December 2026}
}

@article{clspec,
  author  = {Childs, A. M. and Liu, J.-P.},
  title   = {Quantum spectral methods for differential equations},
  journal = {\href{https://doi.org/10.1007/s00220-020-03699-z}{Communications in Mathematical Physics}},
  volume  = {375},
  number  = {2},
  pages   = {1427--1457},
  year    = {2020},
  doi     = {10.1007/s00220-020-03699-z}
}

@article{feynman,
  author  = {Feynman, R. P.},
  title   = {Quantum mechanical computers},
  journal = {\href{https://doi.org/10.1007/BF01886518}{Foundations of Physics}},
  volume  = {16},
  pages   = {507--531},
  year    = {1986}
}

@book{ksv,
  author    = {Kitaev, A. {Yu}. and Shen, A. H. and Vyalyi, M. N.},
  title     = {Classical and Quantum Computation},
  series    = {Graduate Studies in Mathematics},
  volume    = {47},
  publisher = {\href{https://doi.org/10.1090/gsm/047}{American Mathematical Society}},
  year      = {2002}
}

@article{signembedding,
  author  = {Wang, Y. and Liu, J.-P.},
  title   = {Sign embedding quantum algorithms for matrix equations and matrix functions},
  journal = {\href{https://arxiv.org/abs/2604.25333}{arXiv preprint arXiv:2604.25333}},
  year    = {2026}
}

@article{riccati,
  author  = {Wang, J. and Wang, Y. and Li, B. and Liu, J.-P. and Ji, Z.},
  title   = {Near-optimal quantum algorithm and complexity analysis for {Riccati} problems},
  journal = {\href{https://arxiv.org/abs/2609.37207}{arXiv preprint arXiv:2609.37207}},
  year    = {2026}
}
\endgroup

\clearpage
\appendix
\section{Polynomial constructions and bounds}\label{app:poly}

\begin{lemproof}{lem:p}
For $0<|s|\le1$, let $\theta=\arcsin s$, and let $T_n$ denote the Chebyshev polynomial of the first kind. The double-angle identity and the geometric sum formula give
\begin{equation}\label{pfull}
 p_n(s)=\frac{1-T_n(1-2s^2)}{2n^2s^2}
 =\frac{2-e^{2n\theta i}-e^{-2n\theta i}}{n^2(2-e^{2i\theta}-e^{-2i\theta})}=\left|\frac1n\sum_{j=0}^{n-1}e^{2\ii j\theta}\right|^2 .
\end{equation}
Since $T_n(1)=1$, the numerator $1-T_n(1-2s^2)$ is an even polynomial of degree $2n$ with zero constant term. Cancelling $s^2$ gives an even polynomial of degree $2n-2$. The right-hand side is the squared modulus of the average of $n$ complex numbers of modulus one. It extends continuously to the value $1$ at $s=0$, so $0\le p_n(s)\le1$.
\end{lemproof}

\begin{lemproof}{lem:f}
Let $j=\odd{7/(8\Delta)}\ge11$ and take
\begin{equation}\label{fexact}
 f(s)=\frac1{1.86}\int_0^s \frac{\sin(j\arcsin u)}{u}\,\dd u .
\end{equation}
Since $j$ is odd, the integrand is an even polynomial of degree $j-1$. Thus $f$ is an odd polynomial of degree $j$. Let
\[
 I(\theta)=1.86 f(\sin\theta)=\int_0^\theta\sin(jt)\cot t\,\dd t
 \qquad(0\le\theta\le\pi/2).
\]
Since $\cot t$ is nonnegative and decreasing, the integrals over successive half-periods decrease in absolute value. Hence $I$ attains its maximum at $\pi/j$ and its minimum on $[\pi/j,\pi/2]$ at $2\pi/j$. Integrating the power series for $\sin u/u$ term by term and using the first five and six terms of the resulting alternating series gives
\[
 1.851<\int_0^\pi\frac{\sin u}{u}\,\dd u<1.853 .
\]
The substitution $u=jt$ gives, for $0<a\le2\pi$,
\[
 I(a/j)=\int_0^a\frac{\sin u}{u}
 \left(\frac uj\cot\frac uj\right)\,\dd u .
\]
For $0<t<\pi/2$, we have
\(
 1-\frac{t^2}{2}\le\cos t\le t\cot t\le1 .
\)
It follows that
\[
\begin{aligned}
 0\le\int_0^\pi\frac{\sin u}{u}\,\dd u-I(\pi/j)=\int_0^\pi\frac{\sin u}{u}
 \left(1-\frac uj\cot\frac uj\right)\,\dd u\le\frac1{2j^2}\int_0^\pi u\sin u\,\dd u
 =\frac{\pi}{2j^2},
\end{aligned}
\]
and
\[
\begin{aligned}
 0\le I(\pi/j)-I(2\pi/j)=\int_\pi^{2\pi}\frac{|\sin u|}{u}
 \left(\frac uj\cot\frac uj\right)\,\dd u\le\frac1\pi\int_\pi^{2\pi}|\sin u|\,\dd u
 =\frac2\pi .
\end{aligned}
\]
Since $j\ge11$, we obtain
\[
 I(\pi/j)<1.853,\qquad
 I(2\pi/j)>1.851-\frac{\pi}{2j^2}-\frac2\pi>1.20 .
\]
For $a=7/8$ and $a=7/4$, we have
$\sin u/u\ge1-u^2/6\ge0$ on $0<u\le a$. Hence
\[
\begin{aligned}
 I(a/j)
 &\ge\int_0^a
 \left(1-\frac{u^2}{6}\right)
 \left(1-\frac{u^2}{2j^2}\right)\,\dd u\\
 &\ge\int_0^a
 \left(1-\frac{u^2}{6}-\frac{u^2}{2j^2}\right)\,\dd u\\
 &=a-\frac{a^3}{18}-\frac{a^3}{6j^2}
 >\begin{cases}
 0.83,&a=7/8,\\
 1.44,&a=7/4.
 \end{cases}
\end{aligned}
\]
We also have $j\arcsin\Delta\ge7/8$ and $7/4\le j\arcsin(2\Delta)\le2(7/8+2\Delta)/\sqrt{1-4\Delta^2}<\pi$. Together with the monotonicity of $I$ on the first half-period, these bounds give~\eqref{fcond} and $f(s)\ge1.20/1.86=20/31$ for $s\ge2\Delta$.

Finally, for $0<t<\pi/j$, the logarithmic derivative of $\sin(jt)/\sin t$ is $j\cot(jt)-\cot t\le0$, since $t\cot t$ decreases on $(0,\pi)$. Thus $f'$ is nonnegative and decreasing on $[0,2\Delta]$.
\end{lemproof}

\begin{lemproof}{lem:h}
We construct an even polynomial $P$ such that $P(0)=1$ and $|P(s)|\le\xi$ for $1/\kappa\le|s|\le1$. To control $(1-P(s))/s$ near the origin, we first average a Chebyshev polynomial over an interval.

\parthead{Step 1. Construction and degree}
Choose the smallest real number $L\ge9$ such that $\delta=2e^{-L}/\sqrt L\le\xi$. Then $L\le\max\{9,\ln(1/\xi)\}$. Let
\[
 G=\max\left\{L+\tfrac32\sqrt L,\ \frac{L-\sqrt L}{1-(1+\delta)/C_*}\right\},
 \qquad D=2\left\lceil\frac{\kappa G}{2}\right\rceil .
\]
Since $C_*\le9/4$ and $\delta\sqrt L=2e^{-L}<1/10\le C_*-1$, we have
\[
 \frac{15}{11}\le\max\left\{1+\frac{3}{2\sqrt L},\ \frac95\left(1-\frac1{\sqrt L}\right)\right\}
 \le\frac GL\le\frac{C_*}{C_*-1}\le11 .
\]
To see the first inequality, let $x=1/\sqrt L$. The two terms $1+3x/2$ and $9(1-x)/5$ are equal at $x=8/33$, so their maximum is at least $15/11$. Write
\[
 \theta_0=\arcsin(1/\kappa),\qquad b=\frac LD,\qquad a=\theta_0-b,\qquad \omega=\frac{\sqrt L}{D}.
\]
Since $1\le\kappa\theta_0\le\pi/2$, we have $G\le D\theta_0<(\pi/2)(G+2)<18L$. The definition of $G$ and the bounds above give
\begin{equation}\label{hgeometry}
 a\ge\tfrac32\omega,\qquad a+\omega\ge\frac{1+\delta}{C_*}\theta_0,\qquad b\le\frac{11}{15}.
\end{equation}
Set $K(t)=T_D(\cos t/\cos b)$ and $J=\int_0^a K(t)\,\dd t$. We show below that $J>0$. Define
\begin{equation}\label{hconstruct}
 P(\sin\theta)=\frac1{2J}\int_{\theta-a}^{\theta+a}K(t)\,\dd t,\qquad
 h_\kappa(s)=\frac{1-P(s)}{C_*\kappa s}\ (s\ne0),\qquad h_\kappa(0)=0 .
\end{equation}
Since $D$ is even, $K(t)$ is a linear combination of $\cos(2jt)$ for $0\le j\le D/2$. Integrating each term over the interval centered at $\theta$ gives a constant multiple of $\cos(2j\theta)=T_j(1-2\sin^2\theta)$. Thus $P$ is an even polynomial of degree at most $D$. Since $P(0)=1$, cancelling $s$ gives a real odd polynomial $h_\kappa$ with $\deg h_\kappa\le D-1<\kappa G+1$. This proves~\eqref{hinvdeg}.

\parthead{Step 2. Integral estimates}
We first show that for every subinterval $[x,y]$ of $[b,\pi-b]$,
\begin{equation}\label{htail}
 \left|\int_x^y K(t)\,\dd t\right|\le\frac2D .
\end{equation}
Let $u=\arccos(\cos t/\cos b)$. Then $K(t)=\cos(Du)$ and
\[
 \frac{\dd t}{\dd u}=\frac{\cos b\,\sin u}{\sqrt{1-\cos^2 b\cos^2 u}} .
\]
On $[0,\pi]$, this derivative is nonnegative, first increases and then decreases, and has maximum at most $1$. On any subinterval, the sum of its endpoint values and its total variation equals twice its maximum on that subinterval. Integrating $\cos(Du)$ by parts now gives~\eqref{htail}.

On $[0,b]$, we have $K(t)=\cosh(D\psi(t))$, where $\psi(t)=\acosh(\cos t/\cos b)$. Here $K$ is decreasing and bounded below by $1$. Since $\psi(0)=\atanh(\sin b)\ge b$, we have $K(0)\ge e^L/2$. For $0\le t\le3\omega/2\le b/2$, we use $\sin b\ge b-b^3/6\ge0.91b$ to obtain
\[
 \psi(0)-\psi(t)=\int_0^t\frac{\sin u}{\sqrt{\sin^2b-\sin^2u}}\,\dd u
 \le\sin b-\sqrt{\sin^2b-t^2}\le\frac{3t^2}{5b}.
\]
The last step uses $\sin b+\sqrt{\sin^2 b-t^2}\ge(0.91+\sqrt{0.91^2-1/4})b>5b/3$. Since $b/D=\omega^2$ and $\cosh(x-y)\ge e^{-y}\cosh x$ for $y\ge0$, we obtain
\[
 K(t)\ge K(0)\exp\!\left(-\frac{3t^2}{5\omega^2}\right).
\]
Integrating the bound $e^{-z}\ge1-z+z^2/2-z^3/6$ for $z\ge0$ term by term gives $\int_0^{3/2}e^{-3v^2/5}\,\dd v>1.01$. Since $a\ge3\omega/2$, we can use this lower bound for the integral over $[0,3\omega/2]$. If $a>b$, the integral over $[b,a]$ is at least $-2/D$. Combining these estimates gives
\[
 J\ge1.01K(0)\omega-2/D\ge K(0)\omega,\qquad
 \frac1{DJ}\le\delta,\qquad \frac aJ\le36\sqrt L\,e^{-L}<0.014 .
\]
Here we used $DK(0)\omega\ge e^L\sqrt L/2$ and $Da<D\theta_0<18L$.

\parthead{Step 3. Relative error and boundedness on the full interval}
It suffices to consider $s=\sin\theta$ with $0\le\theta\le\pi/2$. For $\theta\ge\theta_0$, we have $[\theta-a,\theta+a]\subseteq[b,\pi-b]$ since $a+b=\theta_0\le\pi/2$. By~\eqref{htail},
\[
 |C_*\kappa s h_\kappa(s)-1|=|P(s)|\le1/(DJ)\le\delta\le\xi,\qquad
 |h_\kappa(s)|\le(1+\delta)/C_*<1 .
\]

For $0\le\theta\le\theta_0$, we show that
\begin{equation}\label{hramp}
 |1-P(\sin\theta)|\le(1+\delta)\frac{\theta}{a+\omega}
 \le C_*\kappa\sin\theta .
\end{equation}
By concavity, $\sin\theta\ge(\theta/\theta_0)\sin\theta_0=\theta/(\kappa\theta_0)$. Together with~\eqref{hgeometry}, this proves the second inequality. To prove the first, let $U(t)=\max\{1,K(t)\}$. On $[0,\pi-b]$, the function $U$ is nonnegative and nonincreasing, and $-1\le K\le U$. Hence
\[
 \int_0^a U(t)\,\dd t\le J+2a .
\]

For $0\le\theta\le a$, taking the difference between the integral in~\eqref{hconstruct} and the one centered at zero gives
\begin{align*}
 2J|1-P(\sin\theta)|
 =\left|\int_0^\theta [K(a-t)-K(a+t)]\,\dd t\right|\le\int_{a-\theta}^a U(t)\,\dd t+\theta
 \le\frac{\theta}{a}(J+3a).
\end{align*}
For $\theta>0$, the last step uses the fact that the average of $U$ over $[a-\theta,a]$ is at most its average over $[0,a]$. Since $a/J<0.014$ and $a\ge3\omega/2$, dividing both sides by $2J$ bounds the right-hand side by $3\theta/(5a)\le\theta/(a+\omega)$.

For $a\le\theta\le\theta_0$, the nonnegativity of $K$ on $[0,b]$, the bound~\eqref{htail}, and the monotonicity of $U$ give
\[
 -\delta\le P(\sin\theta)\le\frac1{2J}\int_0^{2a}U(t)\,\dd t
 \le 1+\frac{2a}{J}<1.03 .
\]
This proves~\eqref{hramp} for $\theta\ge a+\omega$. If $a\le\theta\le a+\omega$, then $\theta-a\le\omega<a$. Subtracting the integral over $[0,\theta-a]$ from the one over $[0,a]$ and using the same lower bound on $[a,\theta+a]$ gives
\[
 2J P(\sin\theta)\ge J-K(0)(\theta-a)-2/D .
\]
Combining this with $P(\sin\theta)<1.03$ and $J\ge K(0)\omega$ gives
\[
 |1-P(\sin\theta)|\le\frac12+\frac{\theta-a}{2\omega}+\delta
 \le(1+\delta)\frac{\theta}{a+\omega}.
\]
For the last inequality, it suffices to compare the two affine functions at the endpoints. At $\theta=a$, we have $1/2+\delta<3/5\le a/(a+\omega)$, and at $\theta=a+\omega$ the two functions agree. This proves~\eqref{hramp} and hence $|h_\kappa(s)|\le1$.
\end{lemproof}

\begin{lemproof}{lem:Q}
By~\eqref{g}, $g$ is a real even polynomial since both $f$ and $h_{1/c_1}$ are real odd polynomials. For $\Delta\le s\le1$, Lemma~\ref{lem:f} gives $c_1\le f(s)\le1$. Substituting $f(s)$ into~\eqref{hfixed} gives~\eqref{gerr}.
By~\eqref{sy}, $s(y)^2=\Delta^2+y^2/\beta^2$. Since $g$ is even, $g(s(y))-g(\Delta)$ is a polynomial in $y^2$ with zero constant term. Cancelling $y$ in~\eqref{Q} therefore gives a real odd polynomial $Q$ of degree $\deg Q=\deg g-1=(\deg f)(\deg h_{1/c_1})$.

We now prove that $|Q(y)|\le2$. Let
\[
 e(u)=\frac{2}{c_1}u h_{1/c_1}(u)-1,\qquad
 H(s)=\frac{s}{f(s)},\qquad g(s)=H(s)[1+e(f(s))]\quad(\Delta\le s\le1).
\]
By~\eqref{hfixed}, $|e|\le\xi$ on $[c_1,1]$. Write $D_e=\deg e<\tfrac92\ln(1/\xi)+2$. Applying Markov's inequality for polynomials on $[c_1,1]$ and using $\ln(1/\xi)\ge9$ gives
\[
 \norm{e'}_\infty
 \le\frac{2D_e^2\xi}{1-c_1}
 \le\frac{2(\frac92\cdot9+2)^2e^{-9}}{1-c_1}<0.81 .
\]
The second inequality uses the fact that $(\tfrac92 u+2)^2e^{-u}$ decreases for $u\ge9$. Let $s=s(y)$. For $0<|y|\le1$, we have $\Delta<s\le1$ and
\[
 |Q(y)|=\frac{|g(s)-g(\Delta)|}{\sqrt{s^2-\Delta^2}}.
\]
For $\Delta<s\le2\Delta$, monotonicity and concavity in Lemma~\ref{lem:f} give $0\le sf'(s)\le f(s)$. Thus $0\le H'(s)\le1/c_1$ and $H(s)f'(s)\le1$. Differentiating $g$ gives
\[
 |g'(s)|\le(1+\xi)/c_1+0.81<3.07,\qquad
 |Q(y)|\le3.07\sqrt{\frac{s-\Delta}{s+\Delta}}\le3.07/\sqrt3<2 .
\]

For $s\ge2\Delta$, the bound $f(s)\ge20/31$ gives $0<g(s)\le(31/20)(1+\xi)s$ and $0<g(\Delta)\le(9/8)(1+\xi)s$. Their absolute difference is at most the larger value, so
\[
 |Q(y)|\le\frac{31(1+\xi)s}{20\sqrt{s^2-\Delta^2}}
 \le\frac{31(1+\xi)}{10\sqrt3}<1.80 .
\]
Together with $Q(0)=0$, this proves the claim.
\end{lemproof}

\section{Preparation of the approximate solution and the residual}\label{app:pair}
\begin{lemproof}{lem:pair}
By Lemma~\ref{lem:p}, $c_2nsp_n(s)$ is an odd polynomial of degree $2n-1$, so it suffices to consider $0<s\le1$. Let $\theta=n\arcsin s$. If $\theta\ge\pi/2$, then $ns\ge n\sin(\pi/(2n))\ge5\sin(\pi/10)>4/3$, so $c_2nsp_n(s)\le c_2/(ns)<1$. If $0<\theta<\pi/2$, then
\[
 c_2nsp_n(s)=\frac43\frac{\sin^2\theta}{\theta}\frac{\theta}{n\sin(\theta/n)}
 <\frac43\cdot0.733\cdot1.017<1 .
\]
Indeed, $\sin^2\theta/\theta$ attains its maximum where $\tan\theta=2\theta$. At this point $\theta>1.15$, so the maximum is $4\theta/(1+4\theta^2)<0.733$. Since $n\ge5$ and $\sin x\ge x-x^3/6$, the second ratio is at most $(1-\pi^2/600)^{-1}<1.017$.

Since $Z=ZP$, we have $|Z|^2=PZ^\dagger ZP$. As $p_n$ is even and $P\phi=\phi$, we have $p_n(|Z|)\phi\in\ran P$. Thus equation~\eqref{pn} uniquely determines $v$ and $t$. The bounds on the two polynomials give $\norm v,\norm w\le1$.

Write $y=\bigl(\begin{smallmatrix}x\\ b\end{smallmatrix}\bigr)$.
Since $Zy=0$ and $\ker|Z|=\ker Z$, we have
\(
 p_n(|Z|)y=p_n(0)y=y .
\)
Decompose $\phi$ orthogonally as
\[
 \phi=\frac{\langle y,\phi\rangle}{\norm y^2}y+\phi_\perp
 =\frac1{1+\norm x^2}y+\phi_\perp,\qquad
 \langle y,\phi_\perp\rangle=0.
\]
Since $p_n(|Z|)$ is Hermitian, we have
\[
 \langle y,p_n(|Z|)\phi_\perp\rangle
 =\langle p_n(|Z|)y,\phi_\perp\rangle
 =\langle y,\phi_\perp\rangle=0 .
\]
Since $\norm Z\le1$ and $p_n$ is nonnegative on $[0,1]$,
$p_n(|Z|)$ is positive semidefinite. Hence
\[
\begin{aligned}
t=\langle\phi,p_n(|Z|)\phi\rangle=\frac{\langle y,p_n(|Z|)y\rangle}{(1+\norm x^2)^2}
+\langle\phi_\perp,p_n(|Z|)\phi_\perp\rangle\ge\frac{\norm y^2}{(1+\norm x^2)^2}
 =\frac1{1+\norm x^2}.
\end{aligned}
\qedhere
\]
\end{lemproof}

\section{Discretization error and linear system for time-independent ODEs}\label{app:mat}
\begin{lemproof}{lem:disc}
\textup{(1)} Let $Z=h\widetilde A$ and $D=e^ZS-I$. Differentiating $e^{sZ}\sum_{k=0}^d(-sZ)^k/k!$ and integrating the derivative from $0$ to $1$ gives
\[
 D=\frac{(-1)^d Z^{d+1}}{d!}\int_0^1 s^d e^{sZ}\,\dd s,\qquad
 \norm D\le\frac{e^h h^{d+1}}{(d+1)!}\le\eta ,
\]
where we used $\norm Z\le h\le1/2$. Since $S$ is a polynomial in $Z$, $D$ commutes with $e^{-Z}$, so $S^j=(I+D)^je^{-jZ}$. By the binomial theorem and~\eqref{trunc}, for $0\le j\le\tau$ we have
\[
 \norm{(I+D)^j-I}\le(1+\norm D)^j-1\le e^{\tau\eta}-1
 \le\min\{\eps/4,0.003\}.
\]
Hence $\norm{S^j}\le1.003\norm{e^{-jZ}}\le1.003M$. Together with $(S^j-e^{-jZ})u_0=((I+D)^j-I)u(jT/\tau)$, this proves~\eqref{disc}.

\noindent\textup{(2)} Since $\tau\ge7$, we have $L>1$. The condition on the number of terms in~\eqref{trunc} is equivalent to $2^{d+1}(d+1)!\ge e^L$. Set $k=2^{\lceil\log_2(2L/\ln L)\rceil}$. Then $2L/\ln L\le k<4L/\ln L$. The inequality $\ln L=2\ln\sqrt L\le 2\sqrt L/e$ gives $2k/e\ge4L/(e\ln L)\ge\sqrt L$. Using $k!\ge(k/e)^k$, we obtain
\[
 2^k k!\ge(2k/e)^k\ge L^{k/2}\ge e^L .
\]
Since $k$ is a power of two, $k-1$ is an admissible truncation order. The minimality of $d$ gives $d+1\le k<4L/\ln L$. Since $\ln(1+\min\{\eps/4,0.003\})=\Theta(\eps)$, we have $L=\Theta(\ln(\tau/\eps))$, which gives the stated bound on the number of terms.
\end{lemproof}
\begin{lemproof}{lem:block}
We first write $B$ explicitly. Let $I=I_N$,
$\gamma_0=5/(2\sqrt\tau)$, and $\gamma_j=1$ for $1\le j<\tau$.
With the variables ordered as in~\eqref{system}, we have
\[
 B=\frac1{c_3}
 \begin{pmatrix}
 B_0 & & & & \\
 -C & B_1 & & & \\
 & \ddots & \ddots & & \\
 & & -C & B_{\tau-1} & \\
 & & & -R & I
 \end{pmatrix},
 \qquad
 B_j=
 \begin{pmatrix}
 \gamma_j I & & & & \\
 \frac{2h}{s_1}\widetilde A & \frac1{s_1}I & & & \\
 & \frac{2h}{s_2}\widetilde A & \frac2{s_2}I & & \\
 & & \ddots & \ddots & \\
 & & & \frac{2h}{s_d}\widetilde A & \frac d{s_d}I
 \end{pmatrix},
\]
\[
 R=\begin{pmatrix}
 I & \frac12 I & \frac14 I & \cdots & 2^{-d}I
 \end{pmatrix},
 \qquad
 C=\begin{pmatrix}
 R\\
 0_{dN\times(d+1)N}
 \end{pmatrix}.
\]
Here $B_j,C\in\mathbb C^{(d+1)N\times(d+1)N}$ and
$R\in\mathbb C^{N\times(d+1)N}$. All blank blocks are zero.

Write the diagonal part of $c_3B$ as $D$. The subdiagonal blocks of each $B_j$ that contain
$\widetilde A$ form the shift term $J$.
The blocks $-C$ and $-R$ form the summation term $U$. Then
\[
 c_3B=D+J+U .
\]
Since $\tau\ge7$ and $k/s_k\le1$, all diagonal entries are at most $1$. The shift maps $(j,k-1)$ to $(j,k)$, with distinct output indices for distinct input indices. Thus $\norm J\le\max_k 2h/s_k\le1$. The rows of the summation term have disjoint supports, so
\[
 \norm U=\left(\sum_{k=0}^d4^{-k}\right)^{1/2}
 \le\frac2{\sqrt3}<\frac43 .
\]
Normalizing the three terms by $1,1,4/3$, respectively, and taking their linear combination directly gives a normalization factor of $10/3$. The lemma requires $c_3=8/3$.

The output of $J$ is supported on indices of positive Taylor order, while the output of $U$ is supported on indices of order zero. The output index therefore determines which term produced the component. This allows us to encode $J$ and $U$ together.
Specifically, prepare the label state $\frac35|0\rangle+\frac45|1\rangle$ and use the label to select the block-encoding of $J$ or $3U/4$, respectively. For any input vector $Y$, the success component is
\[
 \frac35|0\rangle\otimes JY+\frac45|1\rangle\otimes\frac34 UY .
\]
Flip the label if the output order is zero. This resets the label to zero for both terms and leaves the failure flag on the failure component. The resulting block is
\[
 \frac35 J+\frac45\cdot\frac34 U=\frac35(J+U).
\]
By Lemma~\ref{lem:be-lcu}, combining $D$ and $\frac35(J+U)$ with weights $1,5/3$, respectively, gives the normalization factor $1+5/3=8/3=c_3$ and the encoded block $B$. Hence $\norm{B}\le1$. Only $J$ requires a controlled call to $U_A$, and one such call suffices.

We now describe how to implement each term on the index register. Consider the diagonal term first. For $k=0$, a known rotation gives the coefficient. For $k>0$, we need the coefficient $k/s_k$. Since $s_k$ is the smallest power of two greater than or equal to $k$, $\log_2 s_k$ is exactly the bit length of $k-1$, where we take the bit length of $0$ to be zero.

Let $m=\log_2(d+1)$. In a work register initialized to $|0^m\rangle$, prepare the uniform state
\[
 \frac1{\sqrt{s_k}}\sum_{v=0}^{s_k-1}|v\rangle .
\]
To do this, decrement the Taylor order register in place. Denote the bits of $k-1$ by $\beta_i$, with $\beta_0$ the least significant bit. Set $w_m=0$ and compute $w_i=\beta_i\lor w_{i+1}$ in the work qubits from the most significant bit to the least significant bit. Then exactly the lowest $\log_2 s_k$ bits are $1$. Now process the work qubits in the reverse order. When we reach $w_i$, the bit $w_{i+1}$ is still unchanged. Thus, whenever $\beta_i\lor w_{i+1}=1$, we apply $X$ followed by $H$ to $w_i$. This maps each qubit that held a $1$ to $|+\rangle$. Finally, restore the Taylor order to $k$.

Use a flag qubit to mark $v<k$, then apply the inverse of the uniform state preparation. Since the condition $v<k$ selects exactly $k$ integers, the component with the success flag set and all work qubits zero has amplitude $k/s_k$.

For the shift term, first mark the indices with $j<\tau$ and input order less than $d$, then increment the order. Repeat the preceding procedure for the new order $k$, changing the flag condition from $v<k$ to $v=0$. This gives amplitude $1/s_k$. Multiplying the amplitude by $2h$ implements the weighted shift on the index register. The shift term is
\[
 J=\left(\sum_{j=0}^{\tau-1}\sum_{k=1}^{d}\frac{2h}{s_k}
 |j,k\rangle\langle j,k-1|\right)\otimes\widetilde A .
\]
By Lemma~\ref{lem:be-prod}, we obtain an exact block-encoding of $J$ by first implementing the block-encoding of the weighted shift and then calling $U_A$ once on the data register.
This uses $\max\{a,m\}+O(1)$ ancilla qubits in total, and the all-zero check involves at most $m+O(1)$ qubits.

For the summation term, let $a_d=(\sum_{k=0}^d4^{-k})^{1/2}$. Using the binary expansion of the index gives
\[
 \frac1{a_d}\sum_{k=0}^d2^{-k}|k\rangle
 =\frac1{a_d}\bigotimes_{i=0}^{\log_2(d+1)-1}
 \big(|0\rangle+2^{-2^i}|1\rangle\big).
\]
For $j<\tau$, apply the inverse of this product state preparation directly to the Taylor order register. Mark the component of order zero and multiply its amplitude by $3a_d/4$. Changing the sign and incrementing the time index gives $3U/4$. For $j=\tau$, both the summation term and the shift term vanish. On unused indices, we can extend the diagonal term by the identity and the other two terms by zero. This amounts to taking the direct sum of $B$ with $I/c_3$, with $b$ and $\Pi$ both zero on the added block.

The time and Taylor order registers use $b_c$ qubits in total. Preparing the uniform state takes a constant number of elementary gates per work qubit. All-zero checks, comparisons, and addition or subtraction of known constants each take a number of elementary gates linear in the bit length and a constant number of ancilla qubits~\cite{barenco,cuccaro,luoli}. The three terms share the same work qubits. Including the label and flag qubits, we have $a_B=\max\{a,m\}+O(1)$ and use $O(b_c)$ additional elementary gates.
\end{lemproof}

\begin{lemproof}{lem:inv}
With the variables ordered by time and Taylor order, $B$ is block lower triangular with invertible diagonal blocks. It suffices to consider the indices in~\eqref{system}, since the inverse has norm $c_3$ on the added indices.

\parthead{Solution for the initial state}
We first solve $c_3 BY=b$. By~\eqref{basic} and Lemma~\ref{lem:disc},
\[
 \norm{y_{j,0}}=\frac25\sqrt\tau\,\norm{S^ju_0}
 \le\frac25\sqrt\tau\cdot1.003M_u\le0.402\sqrt\tau\,M_u .
\]
Since $2h\le1$, we have $\norm{y_{j,k}}\le\norm{y_{j,0}}/k!$. Thus
\begin{equation}\label{rest}
 \frac{\norm Y^2}{\tau^2 M_u^2}
 \le0.402^2\left(\sum_{k=0}^d\frac1{(k!)^2}+\frac1\tau\right)
 \le0.402^2\left(\frac{73}{32}+\frac1\tau\right)<0.64^2 .
\end{equation}
Here we bounded the sum over $k\ge2$ by a geometric series with first term $1/4$ and common ratio $1/9$. The identity $B^{-1}b=c_3Y$ gives the upper bound $r$ on the solution norm. Also, by~\eqref{disc}, $\norm{S^\tau u_0}\ge0.997\norm{u(T)}\ge0.997r_T$. Since $(2/5)\cdot0.997=0.3988>0.398$, substitution into~\eqref{end-taylor} gives the lower bound $r_\Pi$ on the norm of the target component.

\parthead{Solution for an arbitrary right-hand side}
Now let $g$ be any unit vector with the same block structure as $Y$ and solve $c_3 BY=g$. In what follows, we write $x_j$ for $y_{j,0}$ corresponding to this right-hand side.

Consider a single segment. If the right-hand sides of the Taylor recurrences in this segment all vanish, then $y_{j,k}=(-2h\widetilde A)^k x_j/k!$. For a general right-hand side, denote the additional term by $e_{j,k}$. The recurrence at order $k$ gives
\[
 y_{j,k}=\frac{(-2h\widetilde A)^k}{k!}x_j+e_{j,k},\qquad
 e_{j,0}=0,\qquad
 e_{j,k}=\frac{s_k}{k}g_{j,k}-\frac{2h}{k}\widetilde A e_{j,k-1}.
\]
Let $e$ be the vector obtained by stacking all the $e_{j,k}$, and let $g_{\rm int}$ be the part of $g$ at positive Taylor orders. Since $s_k/k\le2$ and $2h/k\le1/2$ for $k\ge2$, we have
\begin{equation}\label{taylor-ebound}
 \norm e\le2\norm{g_{\rm int}}+\tfrac12\norm e,\qquad
 \norm e\le4\norm{g_{\rm int}} .
\end{equation}
Denote the additional term at time step $j+1$ by $b_{j+1}$. Eliminating the internal variables gives
\[
 x_0=\frac25\sqrt{\tau}\,g_{0,0},\qquad
 x_{j+1}=Sx_j+b_{j+1},\qquad
 b_{j+1}=g_{j+1,0}+\sum_{k=1}^d2^{-k}e_{j,k}.
\]

First consider the contribution of $g_{j,k}$ to $b_{j+1}$. Its coefficient in $e_{j,k}$ is $s_k/k$. Each subsequent step of the recurrence introduces a factor $2h/(k+p)$ for $p\ge1$, which is at most $1/(k+1)$, and halves the summation weight. Thus the norm of the coefficient of $g_{j,k}$ in $b_{j+1}$ is at most
\[
 \frac{s_k}{k}\,2^{-k}\sum_{p\ge0}\left(\frac1{2(k+1)}\right)^p
 \le\begin{cases}
  2/3,& k=1,\\
  3/10,& k=2,\\
  (16/7)2^{-k},& k\ge3 .
 \end{cases}
\]
We used $s_1=1$ and $s_2=2$ in the first two cases and $s_k/k\le2$ in the remaining cases. By the Cauchy--Schwarz inequality and the disjoint supports of the right-hand sides for different segments,
\begin{equation}\label{taylor-c}
 \sum_{i=1}^{\tau}\norm{b_i}^2\le C(1-\norm{g_{0,0}}^2),\qquad
 C=1+\frac49+\frac9{100}+\left(\frac{16}{7}\right)^2\sum_{k\ge3}4^{-k}<1.644 .
\end{equation}
Next consider the recurrence between segments. Expanding $x_{j+1}=Sx_j+b_{j+1}$ recursively gives
\[
 x_j=\frac25\sqrt{\tau}\,S^j g_{0,0}+\sum_{i=1}^j S^{j-i}b_i .
\]
By Lemma~\ref{lem:disc} and the Cauchy--Schwarz inequality,
\begin{equation}\label{taylor-xbound}
 \norm{x_j}
 \le1.003M\left(\frac25\sqrt{\tau}\,\norm{g_{0,0}}+
              \sqrt j\left(\sum_{i=1}^j\norm{b_i}^2\right)^{1/2}\right)
 \le1.003M\sqrt{0.16\tau+Cj}.
\end{equation}
Since $B^{-1}g=c_3Y$, retaining only the block with $j=\tau$ gives
\[
 \norm{\Pi B^{-1}g}=c_3\norm{x_\tau}
 \le \frac83\cdot1.003\sqrt{0.16+C}\,\sqrt\tau\, M
 <3.60\sqrt\tau\,M .
\]

Finally, we bound $\norm{B^{-1}}$. Let
\[
 a_0=1.003^2(0.16+1.644/2),\qquad a_1=1.003^2(0.16+1.644).
\]
Squaring both sides of~\eqref{taylor-xbound}, summing over $0\le j<\tau$, and treating $j=\tau$ separately gives
\[
 \sum_{j=0}^{\tau-1}\norm{x_j}^2\le a_0\tau^2M^2,\qquad
 \norm{x_\tau}^2\le a_1\tau M^2 .
\]
The zeroth-order terms in the first $\tau$ segments, the final component, and all positive-order terms have disjoint supports. The vector $e$ in~\eqref{taylor-ebound} contributes only to the positive-order terms. Using $\sum_{k\ge1}1/(k!)^2\le41/32$ and $\norm e\le4$, we have
\[
 \norm Y^2
 \le\sum_{j=0}^{\tau-1}\norm{x_j}^2+\norm{x_\tau}^2
   +\left(\sqrt{\frac{41}{32}\sum_{j=0}^{\tau-1}\norm{x_j}^2}+4\right)^2 .
\]
Taking the supremum over all unit vectors $g$ and using $M\ge1$ gives
\[
 \frac{\norm{B^{-1}}}{\tau M}
 \le\frac83\sqrt{a_0+\frac{a_1}{\tau}+
             \left(\sqrt{\tfrac{41}{32}a_0}+\tfrac4\tau\right)^2}.
\]
The right-hand side decreases with $\tau$. At $\tau=7,20$, its values are strictly below $5.42,4.49$, respectively. If we pad the index space, the inverse has norm $c_3$ on the unused indices, which does not affect this bound. This proves the upper bound $\kappa$ in~\eqref{kone}.
\end{lemproof}

\section{Discretization error and linear system for time-dependent ODEs}\label{app:td-mat}
\begin{lemproof}{lem:td-disc}
Let $t_k=k\delta$ and $\mathcal U_k=\mathcal U(t_{k+1},t_k)$. We first bound the error in using $E_k=I-\delta A(t_k)$ in place of $\mathcal U_k$. The integral equation and $\norm{A(t)}\le\alpha$ give, for $0\le s\le\delta$,
\[
 \norm{\mathcal U(t_k+s,t_k)}\le e^{\alpha s},\qquad
 \norm{\mathcal U(t_k+s,t_k)-I}\le\int_0^s\alpha e^{\alpha v}\,\dd v=e^{\alpha s}-1 .
\]
We split $E_k-\mathcal U_k$ into two terms as follows.
\[
 E_k-\mathcal U_k=\int_{t_k}^{t_{k+1}}\!\!\big(A(t)-A(t_k)\big)\,\dd t
 +\int_{t_k}^{t_{k+1}}\!\!A(t)\big(\mathcal U(t,t_k)-I\big)\,\dd t .
\]
Let $V_k$ denote the total variation of $A$ on $[t_k,t_{k+1}]$. The first term has norm at most $\delta V_k$. The second has norm at most $e^{\alpha\delta}-1-\alpha\delta\le\alpha^2\delta^2$, where we used $\alpha\delta\le1/2$. By~\eqref{td-mesh},
\[
 \sum_{k=0}^{\tau D-1}\norm{E_k-\mathcal U_k}
 \le\delta(V+\alpha^2T)=:\eta\le\frac{\eps}{32MR}.
\]

We next bound the discrete propagator between any two grid points. For $0\le\ell<k\le\tau D$, consider the product $G_{k,\ell}=E_{k-1}\cdots E_\ell$. Replace each $E_i$ by $\mathcal U_i$, proceeding from right to left. This gives
\[
 G_{k,\ell}-\mathcal U(t_k,t_\ell)
 =\sum_{i=\ell}^{k-1}G_{k,i+1}(E_i-\mathcal U_i)\mathcal U(t_i,t_\ell).
\]
Let $G_*=\max_{0\le\ell\le k\le\tau D}\norm{G_{k,\ell}}$. Since $G_{k,k}=I$, it follows from~\eqref{td-inputs} that
$G_*\le M+G_*M\eta$. Since $M\eta\le\eps/(32R)<1/2$, we have $G_*\le2M$.
Fix $k=\tau D$ and set $G_T=\max_{0\le\ell\le\tau D}\norm{G_{\tau D,\ell}}$. In the expansion above, the exact propagator $\mathcal U(T,t_\ell)$ on the left has norm at most $M_T$, and every $G_{\tau D,i+1}$ in the sum propagates to time $T$. Therefore
\[
 G_T\le M_T+G_T M\eta,\qquad G_T\le2M_T .
\]
For any $k$, set $\ell=0$ in the expansion and apply both sides to $u_0$. Since $G_{k,0}u_0=v_k$ and $\norm{\mathcal U(t_i,0)u_0}=\norm{u(t_i)}\le M_u$, we obtain
\[
 \norm{v_k-u(t_k)}
 \le G_*\eta M_u\le 2M\eta M_u\le\eps r_T/16 .
\]
In particular, $\norm{v_{\tau D}}\ge \norm{u(T)}-\eps r_T/16>0$. By the triangle inequality,
\[
 \left\|\frac{v_{\tau D}}{\norm{v_{\tau D}}}-\frac{u(T)}{\norm{u(T)}}\right\|
 \le\frac{\big|\norm{v_{\tau D}}-\norm{u(T)}\big|+\norm{v_{\tau D}-u(T)}}{\norm{u(T)}}
 \le\eps/8 .
\]
\end{lemproof}

\begin{lemproof}{lem:td-block}
We split $4B$ into five terms as in~\eqref{td-system}. The table shows the action of each term after division by its weight. All unlisted inputs map to zero.
\begin{center}
\renewcommand{\arraystretch}{1.18}
\begin{tabular}{@{}cll@{}}
\toprule
Weight & Input and output indices & Action on the data\\
\midrule
$1$ & All indices unchanged & Scale only $x_0$ by $1/\sqrt\tau$\\
$1$ & $x_j\to x_{j+1}$ & $-I$\\
$1$ & $x_j\to Y_j$ & $-P$\\
$h\alpha$ & $Y_j\to Y_j$ & $J\mathcal A_j/\alpha$\\
$h\alpha$ & $Y_j\to x_{j+1}$ & $P^\dagger\mathcal A_j/\alpha$\\
\bottomrule
\end{tabular}
\end{center}
Here $0\le j<\tau$. Every row sum and column sum of $J$ is at most $1$, so $\norm J\le1$. After division by their weights, all five terms are contractions. The weights sum to $3+2h\alpha\le4$. If $2h\alpha<1$, assign the remaining weight $1-2h\alpha$ to the zero matrix. By Lemma~\ref{lem:be-lcu}, taking the linear combination with the indicated weights and dividing by $4$ gives a block-encoding of $B$ with normalization factor $1$.

On unused indices, extend the first term by the identity and all other terms by zero. This amounts to taking the direct sum of $B$ with $I/4$. Both $b$ and $\Pi$ vanish on the added block, so the bounds in~\eqref{td-k} are unchanged.

Let $m=\log_2D$ and $|e\rangle=H^{\otimes m}|0^m\rangle$. Then $P=|e\rangle\otimes I_N$. The $b_c$ index qubits belong to the data register of $B$, and $m$ of them encode the index within a segment. The first term requires only a known rotation controlled by the index. For each remaining term, first use a flag qubit to mark invalid inputs. The second term increments the segment index in place. The third term flips the index bit that distinguishes $x_j$ from $Y_j$ and applies $H^{\otimes m}$ to the register holding the original index within the segment to prepare $|e\rangle$. Both the second and third terms carry a minus sign. Each of the first three terms uses only a constant number of ancilla qubits.

The last two terms both take $Y_j$ as input. Since $D$ is a power of two, concatenating the binary representations of $j$ and $k$ gives the time index $jD+k$. Thus these terms can share one call to $U_A$ in~\eqref{td-oracle}, controlled by the branch label. Its success block acts on segment $j$ as $\mathcal A_j/\alpha$.

The fourth term also requires a block-encoding of $J$. For input $|\ell\rangle\otimes|\psi\rangle$, use an $m$-qubit work register to prepare $|e\rangle$. For row index $k$, flip a flag qubit initialized to zero if $\ell\ge k$. Swap the row and column index registers. The work register now holds the original column index $\ell$. Apply $H^{\otimes m}$ to this register. Selecting the component in which the flag and the work register are both zero gives
\[
 J\big(|\ell\rangle\otimes|\psi\rangle\big)
 =\frac1D\sum_{k=\ell+1}^{D-1}|k\rangle\otimes|\psi\rangle .
\]
By Lemma~\ref{lem:be-prod}, calling $U_A$ and then applying the block-encoding of $J$ gives $J\mathcal A_j/\alpha$. To provide the $m$ work qubits, we can reuse $\min\{a,m\}$ of the ancilla qubits of $U_A$. Between the two calls, we need only one flag qubit to record whether all shared qubits are zero. The remaining ancilla qubits are left unchanged. Thus the fourth term uses $\max\{a,m\}+O(1)$ ancilla qubits in total.

For the fifth term, after calling $U_A$, apply $H^{\otimes m}$ to the register holding the original index within the segment and mark the nonzero components. The all-zero component corresponds to $P^\dagger=\langle e|\otimes I_N$. Then set the output index to $(j+1,0,0)$. This uses $a+O(1)$ ancilla qubits in total.

All branches share the work qubits. The branch label and the failure flag together use a constant number of qubits. All-zero checks, comparisons, and addition or subtraction of known constants each take a number of elementary gates linear in the bit length and a constant number of ancilla qubits~\cite{barenco,cuccaro,luoli}. The all-zero check on the shared qubits involves at most $m$ qubits. Thus, including the index operations, the total cost is $O(b_c)$ additional elementary gates and $a_B=\max\{a,m\}+O(1)$ ancilla qubits.
\end{lemproof}

\begin{lemproof}{lem:td-inv}
Let $H_j=(I+hJ\mathcal A_j)^{-1}$. Since $\norm{hJ\mathcal A_j}\le h\alpha\le1/2$, $H_j$ exists and $\norm{H_j}\le2$. For any right-hand side, we first find $x_0$ from the first row. Given $x_j$, we can solve for $Y_j$ and then $x_{j+1}$. Thus $B$ is invertible.

\parthead{Step 1. Recurrence within a segment}
First suppose that on segment $j$ the internal equations and the equation at the end of the segment all have zero right-hand sides. In this case, writing these two groups of equations in~\eqref{td-system} in block form gives~\eqref{td-sum}. Subtract consecutive equations in the first line. Then divide the second line by $\sqrt D$ and subtract the equation for $k=D-1$ in the first line. This gives
\[
 Y_{j,k+1}=E_{jD+k}Y_{j,k}\quad(0\le k<D-1),\qquad
 \frac{x_{j+1}}{\sqrt D}=E_{(j+1)D-1}Y_{j,D-1}.
\]
Starting from $Y_{j,0}=x_j/\sqrt D$ and iterating, we obtain $x_{j+1}=G_{(j+1)D,jD}x_j$. On the other hand, substituting $Y_j=H_jPx_j$ into the equation at the end of the segment and using the fact that $x_j$ is arbitrary, we obtain
\[
 G_{(j+1)D,jD}=I_N-hP^\dagger\mathcal A_jH_jP .
\]
\parthead{Step 2. Solution for the initial value}
For $4BY=b$, we have $x_0=\sqrt\tau\,u_0$. Applying the recurrence above to each segment gives
\[
 x_j=\sqrt\tau\,v_{jD},\qquad
 Y_{j,k}=\sqrt{\frac{\tau}{D}}\,v_{jD+k}.
\]
Since $B^{-1}b=4Y$, this proves~\eqref{td-x}. The bound $\norm{v_{\tau D}}\ge (1-\eps/16)r_T$ gives $\norm{\Pi B^{-1}b}\ge r_\Pi$. By~\eqref{td-disc}, the solution vector at each grid point has norm at most $(1+\eps/16)M_u$. Summing the squared norms separately over the $\tau+1$ boundary components and the $\tau D$ internal components gives
\[
 \norm{B^{-1}b}\le4\sqrt{\tau(\tau+1)+\tau D\cdot\tau/D}\,(1+\eps/16)M_u
 \le6\tau M_u,
\]
where we used $\tau\ge7$ and $\eps\le1/4$.

\parthead{Step 3. Norms of the inverse and its last block row}
For any unit vector $g$, consider the linear system $4BY=g$. Denote the components of $g$ corresponding to the rows of~\eqref{td-system} by $g_0,d_j,g_{j+1}$, respectively. Then
\begin{align*}
 x_0&=\sqrt\tau\,g_0,\qquad Y_j=H_j(Px_j+d_j),\\
 x_{j+1}&=G_{(j+1)D,jD}x_j+g_{j+1}-hP^\dagger\mathcal A_jH_jd_j .
\end{align*}
Repeated substitution gives
\[
 x_j=\sqrt\tau\,G_{jD,0}g_0+
 \sum_{i=0}^{j-1}G_{jD,(i+1)D}
 \big(g_{i+1}-hP^\dagger\mathcal A_iH_id_i\big).
\]
Using $\norm{hP^\dagger\mathcal A_iH_i}\le1$ and the Cauchy--Schwarz inequality, we have
\[
 \sqrt\tau\,\norm{g_0}+\sum_{i=0}^{j-1}(\norm{g_{i+1}}+\norm{d_i})
 \le\sqrt{\tau+2j}\,\norm g\le\sqrt{3\tau}.
\]
In the expression for $x_\tau$, the first index of each discrete propagator is $\tau D$, so Lemma~\ref{lem:td-disc} bounds its norm by $2M_T$. For general $x_j$, we use the bound $2M$. This gives
\[
 \norm{x_\tau}\le2\sqrt{3\tau}\,M_T,\qquad
 \max_{0\le j\le\tau}\norm{x_j}\le2\sqrt{3\tau}\,M .
\]
The first bound gives $\norm{\Pi B^{-1}g}=4\norm{x_\tau}\le8\sqrt{3\tau}\,M_T$. Let $X_{\rm bd}$ and $Y_{\rm int}$ be the vectors obtained by stacking the boundary and internal components, respectively. The second bound gives
\begin{align*}
 \norm{X_{\rm bd}}&\le2\sqrt{3\tau(\tau+1)}\,M\le2\sqrt6\,\tau M,\\
 \norm{Y_{\rm int}}&\le2\left(\sqrt\tau\max_j\norm{x_j}+1\right)
      \le(4\sqrt3+2)\tau M.
\end{align*}
Since the boundary and internal components have disjoint supports,
\[
 \norm{B^{-1}g}=4\sqrt{\norm{X_{\rm bd}}^2+\norm{Y_{\rm int}}^2}
 \le4\sqrt{24+(4\sqrt3+2)^2}\,\tau M<48\tau M .
\]
Taking the supremum over all unit vectors $g$ proves~\eqref{td-k}.
\end{lemproof}

\end{document}